\documentclass[a4paper,11pt]{article}
\usepackage{jinstpub} 
\usepackage[section]{placeins}
\usepackage{multirow}
\usepackage{doi}
\title{\boldmath Characterization of a Low Noise Analog Front-End ASIC for the Gotthard Detector}

\author[a,1]{Marius Hürst,\note{Corresponding author.}}
\author[a]{Michele Anastasi,}
\author[a]{Anna Bergamaschi,}
\author[a]{Martin Brückner,}
\author[a]{Maria Del Mar Carulla Areste,}
\author[a]{Tomáš Celko,}
\author[a]{Roberto Dinapoli,}
\author[a]{Simon Ebner,}
\author[a]{Simone Emiliani,}
\author[a]{Khalil Daniel Ferjaoui,}
\author[a]{Lars Erik Fröjd,}
\author[a]{Viveka Gautam,}
\author[a]{Iason Giannopoulos,}
\author[a]{Dominic Greiffenberg,}
\author[a]{Shqipe Hasanaj,}
\author[a]{Viktoria Hinger,}
\author[a]{Vadym Kedych,}
\author[a]{Thomas King,}
\author[a]{Shuqi Li,}
\author[a]{Carlos Lopez Cuenca,}
\author[a]{Leonid Lunin,}
\author[a]{Alice Francesca Mazzoleni,}
\author[a]{Davide Mezza,}
\author[a]{Scharon Moses,}
\author[a]{Konstantinos Moustakas,}
\author[a]{Aldo Mozzanica,}
\author[a]{Martin Müller,}
\author[a]{Jonathan Franklin Mulvey,}
\author[a]{Christian Ruder,}
\author[a]{Bernd Schmitt,}
\author[a]{Saverio Silletta,}
\author[a]{Dhanya Thattil,}
\author[a]{Xiangyu Xie,}
\author[a]{Jiaguo Zhang}

\affiliation[a]{Paul Scherrer Institut,\\
Forschungsstrasse 111,\\
5232 Villigen PSI,\\
Switzerland}

\emailAdd{marius.huerst@psi.ch}

\abstract{
A novel analog front-end for the charge-integrating Gotthard-III application-specific integrated circuit has been designed to optimize noise performance. This study presents a comprehensive characterization of its gain, equivalent noise charge , signal-to-noise ratio, capacitive strip-to-strip coupling, and speed, comparing its performance to the existing Gotthard~II currently used at X-ray free-electron lasers . The ASIC comprises 96 readout channels featuring two distinct preamplifier designs and two low-pass filter options before a pipelined correlated double sampling stage. Simulations were made to predict detector performance prior to measurements using X-ray fluorescence photons and an infrared laser. The analysis reveals an absolute minimum mean ENC of 111 $e^{-}_{rms}$ for the first preamplifier design with tunable bias. This lowers the minimum detectable energy for single photons from 5.4 keV of Gotthard~II to 2.0 keV at an SNR of 5 using the large filter resistor option. However, achieving this low noise requires a compromise in speed, limiting the frame rate to approximately 500 kHz. Alternatively, frame rates exceeding 1 MHz can be achieved with an ENC of 127 $e^{-}_{rms}$ using a smaller filter resistance, corresponding to a minimum detectable single-photon energy of 2.3 keV. The tunable bias of the preamplifier facilitates the optimization of detector performance for various experimental scenarios. Additionally, the second preamplifier architecture with a fixed bias exhibits an ENC of 150 $e^{-}_{rms}$ and a frame rate greater than 1 MHz, making it a viable candidate for a future Gotthard-III version.}


\newcommand{\ignore}[1]{}

\begin{document}
\maketitle
\flushbottom

\section{Introduction}
\label{sec:intro}

\ignore{\textbf{First introduce Gotthard/Gotthard-II and their applications at EuXFEL.}
\textbf{Then a few sentences about its limitation due to noise.}
\textbf{Finally, mention that we developed a low noise analog front-end ASIC to optmize the noise performance for the next generation of Gotthard-III.}
\textbf{Before entering the next second, we need to introduce the paper structures: Sec 2 on the new analog FE, Sec 3 on simulation: DC gains and working voltage, Sec 4 on measured noise, SNR, coupling, signal settling time.}}

Gotthard is a hybrid silicon microstrip detector developed by the PSI detector group for energy dispersive experiments at X-ray Free Electron Lasers (XFELs). The Gotthard-II detector~\cite{XES1} was specifically designed to accommodate MHz X-ray pulses delivered in burst mode at the European XFEL (EuXFEL) \cite{EUXFEL1,EUXFEL2} and has been installed across all experimental instruments and tunnels at the facility. Primary applications include X-ray beam diagnostics \cite{BeamDia1,BeamDia2}, photon arrival-time monitoring (PAM) \cite{PAM1, PAM2}, data tagging for pump-probe experiments, and X-ray emission spectroscopy (XES) \cite{XES1, XES2, XES3, XES4, XES5, XES6}. The noise level of the Gotthard-II detection system is approximately $270~e^{-}_{\text{rms}}$ \cite{XES1}; this performance is sufficient for experiments that require a large dynamic range or single photon detection of X-ray energies $\geq$ 5.4 keV.

For experiments characterized by low photon intensities on the detector, such as X-ray emission 
spectroscopy (XES), which employ liquid solutions with low sample concentrations, noise performance becomes critical. The minimal detectable single-photon energy is directly determined by the absolute noise value, and thus only elements producing fluorescence photons with sufficiently high energy can be reliably detected with negligible dark noise counts. Gotthard-II is capable of detecting the $K_{\alpha}$ fluorescence of chromium (5.4 keV), but is unable to detect single photons of elements with a lower atomic number, e.g. calcium, potassium or chlorine (3.7 keV, 3.3 keV, 2.6 keV respectively) \cite{KALPHA}. Consequently, the development of a noise-optimized, next-generation analog front-end for Gotthard is essential for these applications~\cite{XES1, XES2, XES3, XES4, XES5, XES6} and can open up new possibilities for users.

This paper describes the new analog front-end application-specific integrated circuit (ASIC) for noise optimization in section 2, SPICE simulation results of different preamplifier architectures implemented in the ASIC in section 3 as well as X-ray and infrared (IR) laser measurement results showing gain, equivalent noise charge (ENC), signal-to-noise ratio (SNR), capacitive coupling characteristics, and detector speed in section 4. Finally, section 5 summarizes the key findings.

\section{The new analog front-end ASIC}

\begin{figure}[htbp]
\centering
\includegraphics[width=0.95\textwidth]{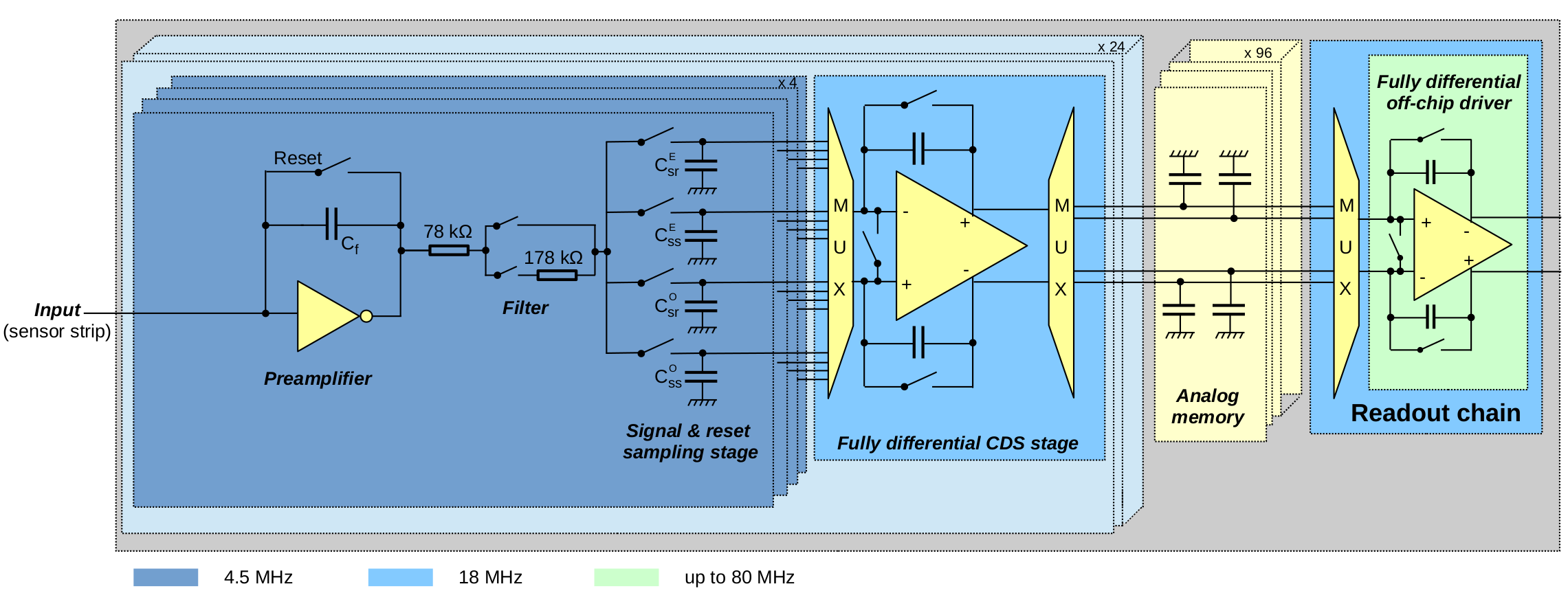}
\caption{Schematic of the new Gotthard analog front-end ASIC. The architecture comprises 96 channels, with each sensor strip connected to a single readout channel. The dark blue region illustrates the analog front-end, which includes a charge-sensitive preamplifier, filter resistors, and a sampling stage operating at a maximum frequency of 4.5 MHz. A fully differential correlated double sampling (CDS) circuit, highlighted in light blue, processes and amplifies the signals from four channels; consequently, this stage operates at 18 MHz. To retain data prior to digitization, the prototype ASIC utilizes 96 analog storage cells. These units store a single frame, which is, differently from Gotthard II, digitized by subsequent off-chip analog-to-digital converter (ADC).\label{fig:FE}}
\end{figure}

The new analog front-end prototype ASIC for Gotthard-III has been fully designed by the Center for Photon Science detector group at PSI and is manufactured using UMC 110nm technology. It comprises 96 channels, where the first 48 channels implement preamplifiers with configurable bias settings, whereas the second 48 channels implement a fixed reference preamplifier design, based on the Gotthard II architecture. As shown in Figure~\ref{fig:FE}, each channel of the front-end comprises an inverting charge-sensitive amplifier (CSA) connected via wire bonding to one sensor strip. The preamplifier integrates the input signal over a predefined period on its feedback capacitor. The charges stored on the feedback capacitor can be removed by a "Reset" switch connected in parallel, which shortens the input and output of the capacitor to discharge it and resets the preamplifier. The preamplifier output is connected to a filter stage, where two filter resistors (either 78 $k\Omega$ or 256 $k\Omega$) can be selected. These resistors create a low-pass filter in combination with the capacitors in the subsequent "Signal \& reset sampling stage". The sampling stage for each channel has 4 capacitors and is controlled by 4 switches. The signal readout is performed in a pipeline fashion, so two capacitors ($C^{E/O}_{ss}$ and $C^{E/O}_{sr}$) are used for "even" sampling cycles ($C^{E}$) and two capacitors for "odd" sampling cycles ($C^{O}$). This means that while the "even" capacitors are connected to the preamplifier output, the "odd" capacitors can be readout by the following stages and vice versa. The $C^{E/O}_{sr}$ sampling capacitor is used to sample the dark signal shortly after the preamplifier is reset, while the other $C^{E/O}_{ss}$ is used to sample the photon signal. It should be noted that the large feedback capacitors of the preamplifier originally designed in Gotthard-II for dynamic gain switching function have been disconnected in order to reduce the parasitic capacitance for the noise optimization, therefore reducing the dynamic range.

\FloatBarrier

\begin{figure}[htbp]
\centering
(a) \includegraphics[width=0.45\textwidth]{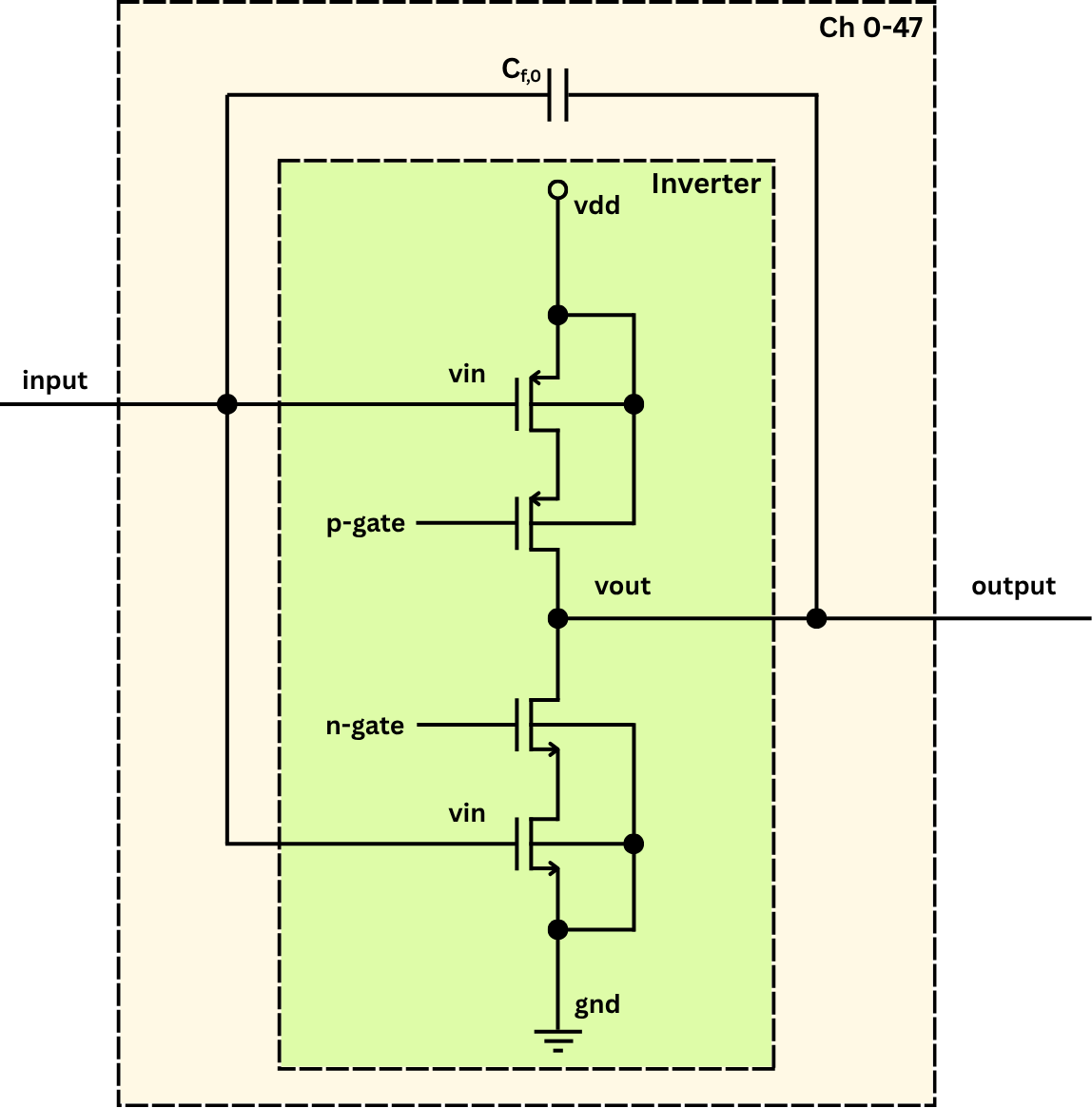}
(b) \includegraphics[width=0.45\textwidth]{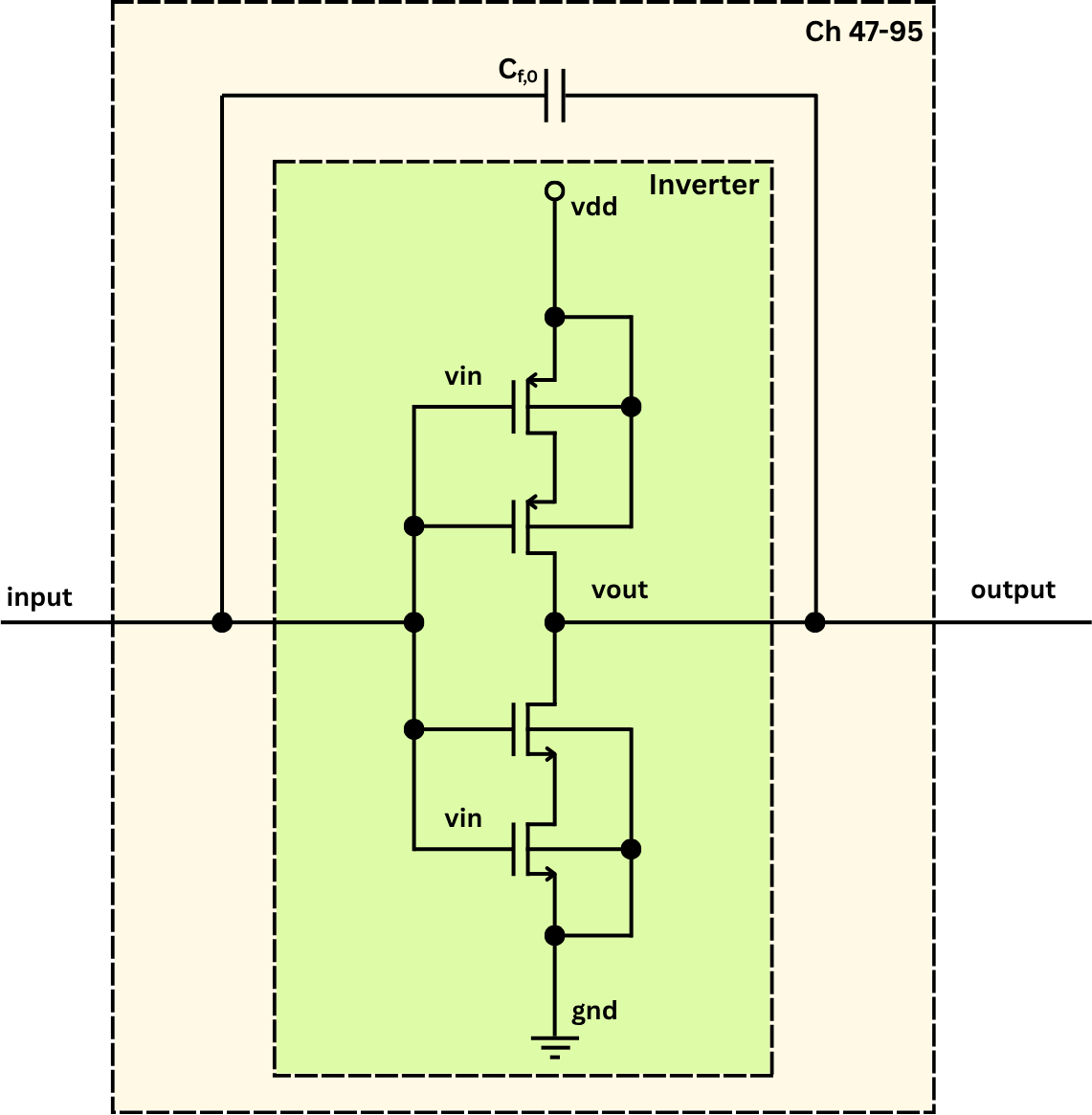}
\caption{(a) Schematic of the first 48 channel charge-sensitive preamplifier design. An inverter consisting of 2 NMOS and 2 PMOS transistors serves as the amplifier. The feedback capacitor $C_f$ converts the incoming photocurrent into a voltage. The gates of the inner two transistors are connected to two external bias voltages, that control the CSA's behavior. (b) Schematic of the second 48 channel charge-sensitive preamplifier design. An inverter consisting of 2 NMOS and 2 PMOS transistors serves as the amplifier. The gates of the inner two transistors are also connected to the input, which means that no external control on the preamplifier parameters is possible. \label{fig:PreAmpDesign}}
\end{figure}

The inverter circuit of the first 48 channel’s preamplifier consists of two n-type metal-oxide-semiconductor field-effect transistors (MOSFET) and two p-type MOSFETs connected in series, as shown in Figure~\ref{fig:PreAmpDesign}. The output is located between the PMOS and NMOS transistors. The gate of the outer PMOS and NMOS transistors is connected to the input node of the front-end and thus directly to one sensor strip. The gate voltage of the two inner MOSFETs can be controlled by an external bias voltage and thus change the characteristics of the preamplifier, e.g. the DC gain, operating point, etc. The second 48 channels feature a similar inverter design. The main differences are that the p- and n-gates of the inner MOSFETs are also connected to the input node, which cannot be tuned, and that the transistors of the first 48 channels are approximately 30\% smaller in their design dimensions.

\FloatBarrier

\section{Simulation results}
\label{subsec:simulation}

The behavior of the preamplifier in the front-end electronic is investigated by using circuit simulations prior to the measurements.
Important parameters that can be reliably simulated are the DC gain $A_{DC}$, and the working voltage $V_{wv}$. The DC gain $A_{DC}$ refers to the ratio between the change in output voltage and the change in input voltage for DC signals. A high DC gain amplifier maintains the input node at an almost constant voltage. As a result, the input behaves as a virtual ground with ideally zero voltage variation when a signal is present. For charge-sensitive amplifiers, a high DC gain  suppresses capacitive strip-to-strip coupling arising from the interstrip capacitance and maximizes the fraction of the signal charge transferred to the feedback capacitor of the considered channel. Increasing the DC gain therefore reduces the cross-talk between neighboring strips \cite{signal_settling}. The working voltage $V_{wv}$ corresponds to the output voltage of the preamplifier at its operating point and can range between ground and $V_{dd}$. The preamplifier design for the first 48 channels incorporates two configurable MOSFETs. The configuration of these transistors significantly impacts the output level, as they can pull it either to the $V_{dd}$ supply voltage or to ground in the extreme case.

\begin{figure}[htbp]
\centering
(a) \includegraphics[width=0.45\textwidth]{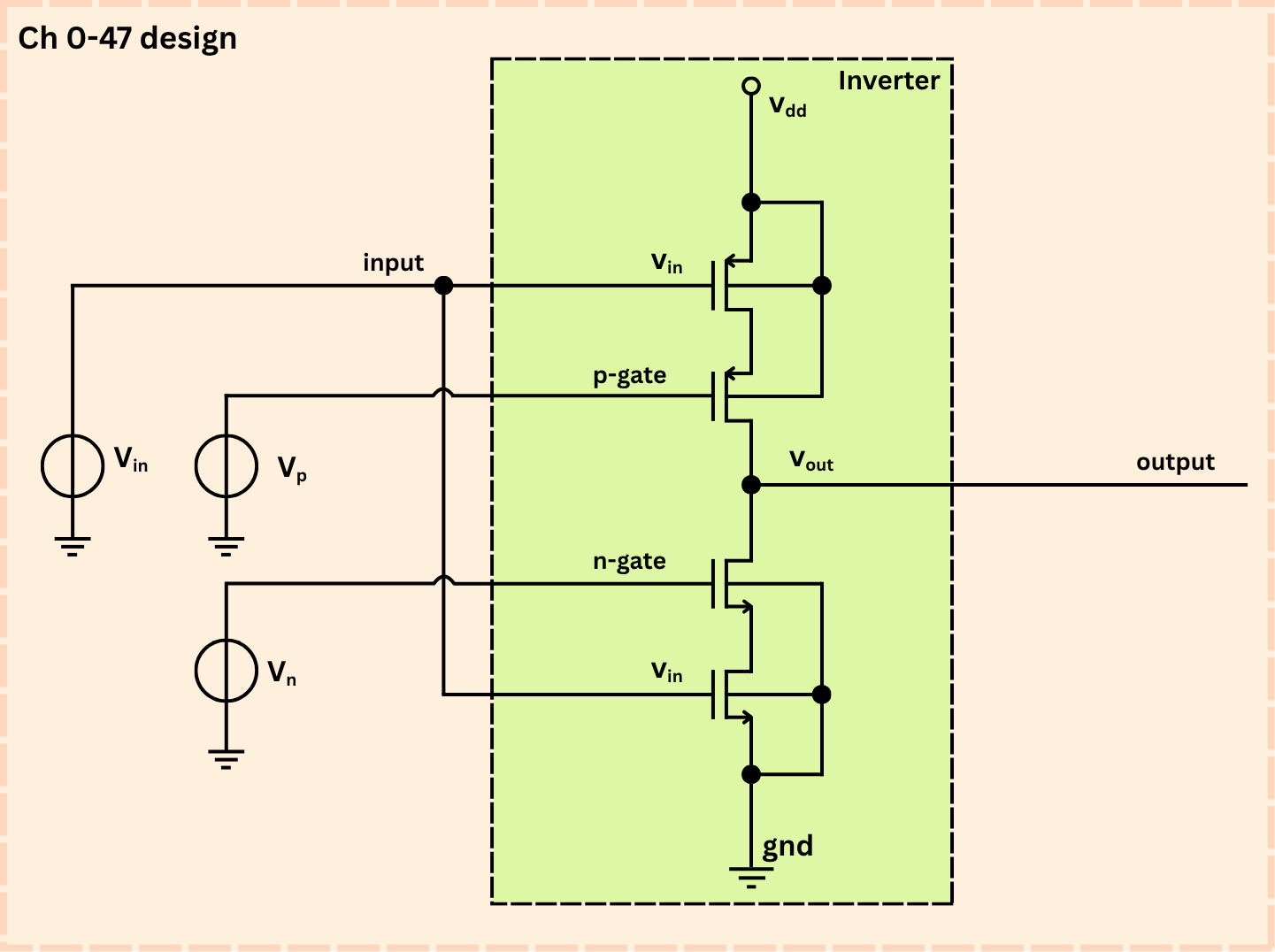}
(b) \includegraphics[width=0.45\textwidth]{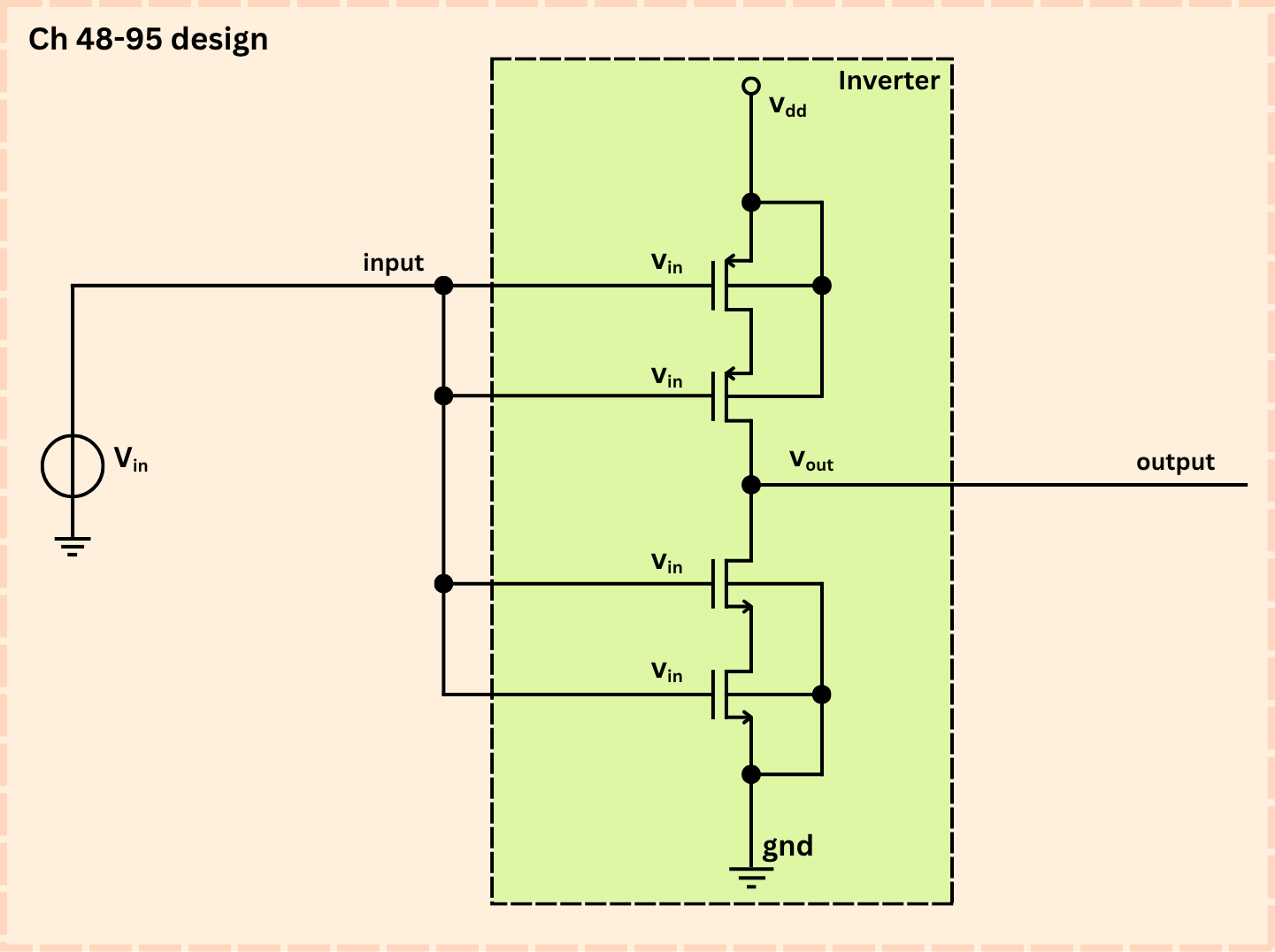}
\caption{(a) Simulated circuit of the first 48 channels of the analog FE. The input, $V_{dd}$ and the p- and n-gates are connected to DC voltage supplies. (b) Simulated circuit of the second 48 channels. \label{fig:inverter}}
\end{figure}
\FloatBarrier

The two preamplifier designs are simulated in an open-loop circuit as shown in Figure~\ref{fig:inverter}. The physical size of the transistors varies between the inner and outer transistors, as well as between the designs of the first and second 48 channels. The input, $V_{dd}$ (1.4 V)\footnote{We are aware that 1.4 V exceeds the nominal 1.2 V rating of the UMC 110 nm process. However, based on our experience with other ASICs featuring analog readout circuitry that have operated reliably at this voltage, we have not encountered any issues.} and the p- and n-gates are connected to ideal constant voltage supplies. A DC-DC simulation is used to compute the relation between $V_{out}$ and $V_{in}$, from which the DC gain and the working voltage can be obtained with a derivative.


\begin{figure}[htbp]
\centering
(a) \includegraphics[width=0.45\textwidth]{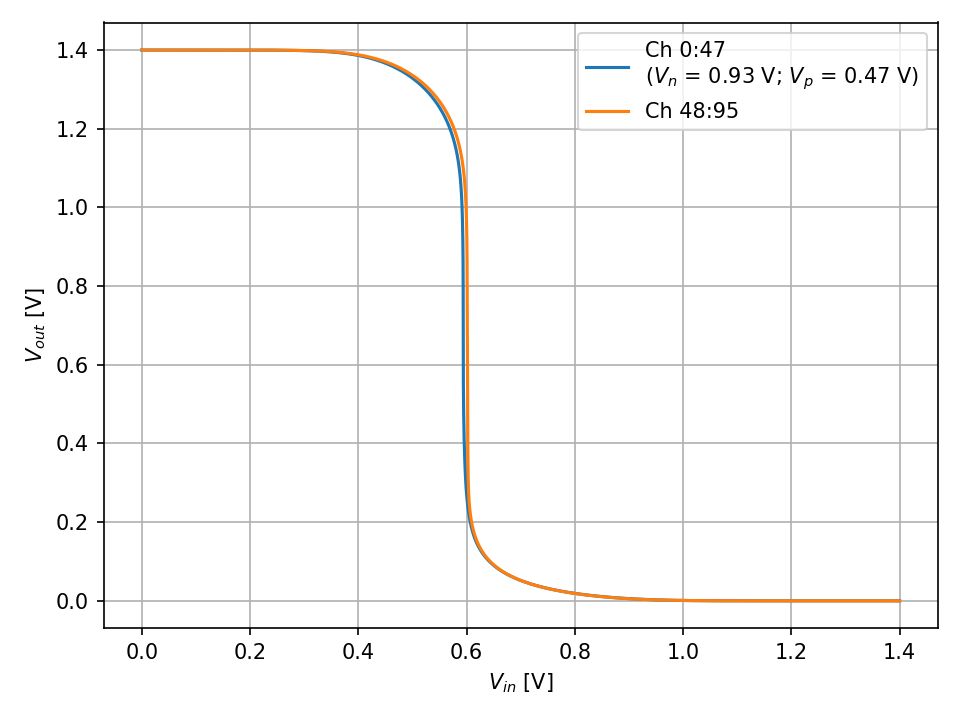}
(b) \includegraphics[width=0.45\textwidth]{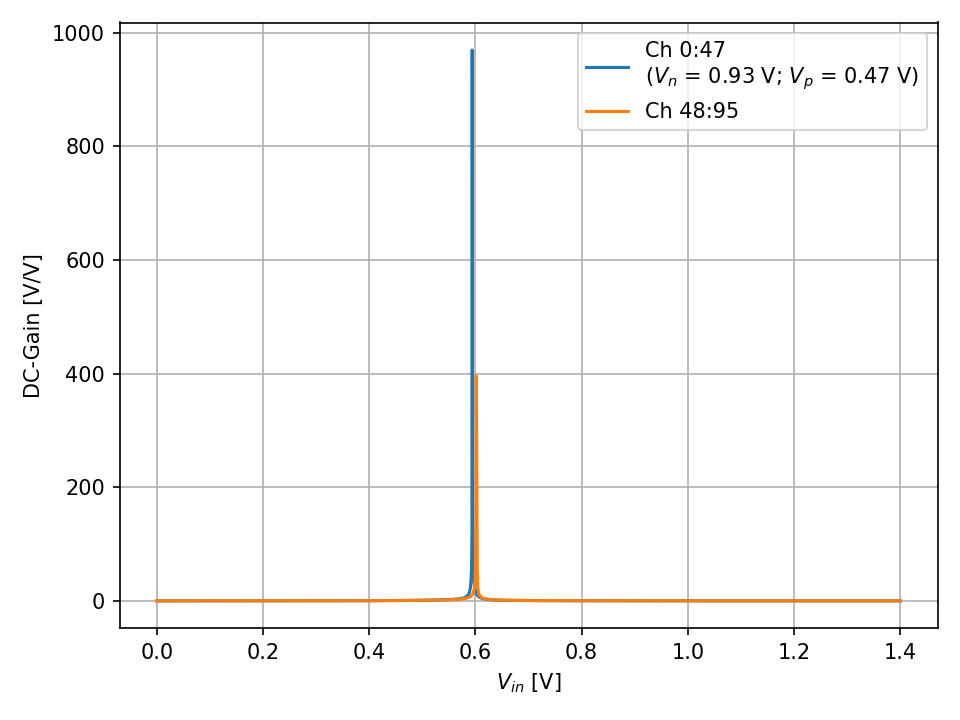}
\caption{DC-DC simulation result for the both preamplifier designs. (a) Output voltage as a function of the input voltage. Note that an n-gate voltage of 0.93 V and a p-gate voltage of 0.47 V were set for the preamplifier design of the first 48 channels. (b) Derived DC gain of both preamplifier designs at given voltages. \label{fig:Vin_Vout_Curve}}
\end{figure}
\FloatBarrier


Figure~\ref{fig:Vin_Vout_Curve}(a) shows the simulated $V_{out}$ as a function of $V_{in}$ for the two preamplifier designs with an operating point of the first 48 channel's preamplifier at a n-gate voltage of 0.93 V and a p-gate voltage of 0.47 V as an example. The DC gain can be obtained from the gradient $\bigl|\frac{\Delta V_{\mathrm{out}}}{\Delta V_{\mathrm{in}}}\bigr|$ of the resulting sigmoid-shaped curve $V_{out}$-$V_{in}$, as shown in Figure~\ref{fig:Vin_Vout_Curve}(b). The operating point of the amplifier is defined as the input voltage at which the DC gain is maximal; this voltage is also referred to in the following as the "working voltage" of the amplifier. Simulations and extraction of the DC gain and working voltage have been performed for various p- and n-gate voltages, as well as for the second 48 channel's preamplifier.

\begin{figure}[htbp]
\centering
(a) \includegraphics[width=0.45\textwidth]{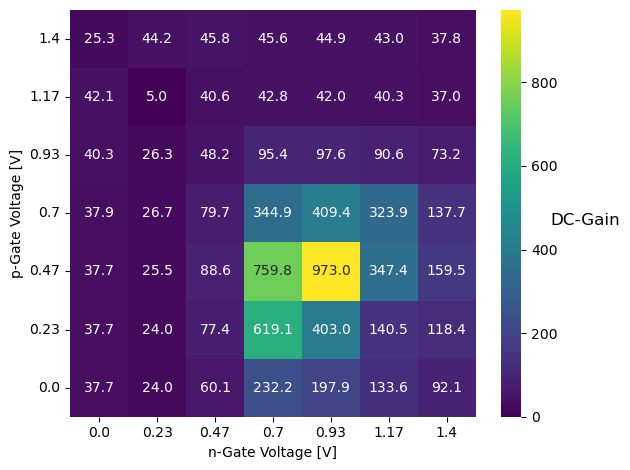}
(b) \includegraphics[width=0.45\textwidth]{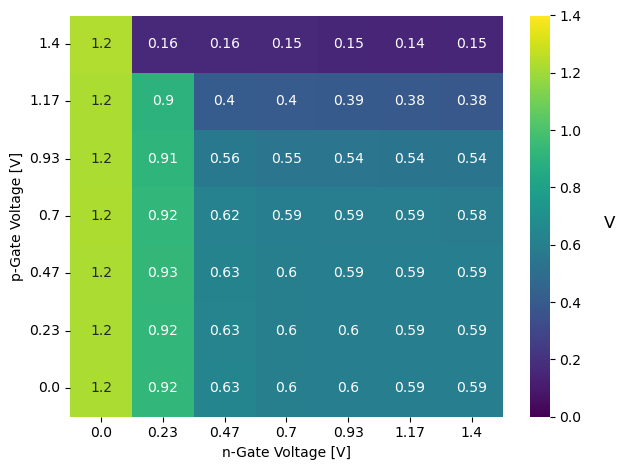}
\caption{(a) Simulated 2D map of the DC gain for the entire range of n- and p-gate voltages. P-gate voltages are plotted on the y-axis and n-gate voltages on the x-axis. A local plateau with high values can be seen at around 0.9 V n-gate and 0.5 V p-gate voltage with a peak of 973. (b) 2D map of the simulated working voltage. The highest value is 1.2 V, which almost approaches the maximum of 1.4 V $V_{dd}$. The lowest value is 0.14 V, which is close to the ground level. A stable region can be observed at p-gate voltages between 0 V and 0.7 V and at n-gate voltages between 0.5 V and 1.4 V.  \label{fig:DCGain_Map}}
\end{figure}
\FloatBarrier

The results of the first 48 channel's preamplifier are shown as 2D maps in Figure~\ref{fig:DCGain_Map}, where the x and y-axes refer to the n- and p-gate voltages and the z-value to the DC gain (Figure~\ref{fig:DCGain_Map}(a)) and working voltage (Figure~\ref{fig:DCGain_Map}(b)), respectively.

A region with the highest DC gain of 973 can be found at 0.5 V p-gate and 0.9 V n-gate voltage in Figure~\ref{fig:DCGain_Map}(a). Thus, the highest DC gain setting is expected to have low strip coupling, while the dark blue region is predicted to perform poorly in this context, resulting in a higher cross-talk between neighboring strips. The DC gain of the second 48 channels preamplifier is 396, according to the simulation.

The working voltage map is shown in Figure~\ref{fig:DCGain_Map}(b). The nominal working voltage is between 0.59 and 0.63 V, which is very consistent over a large region of the n- and p-gate voltages. According to the simulation, within this range, the detector remains fully functional and can be used with any setting. The regions where the output level is almost pulled to $V_{dd}$ or ground can be seen at the lowest n-gate voltages and the highest p-gate voltages. In the simulated case of the lowest n-gate voltage (0.0 V), the NMOS transistors are non-conductive and the output is pulled close to $V_{dd}$. In comparison, at the highest p-gate voltage (1.4 V), the PMOS transistors are non-conductive, and the output is pulled close to ground. In this region, the preamplifier inverters no longer operate correctly. Consequently, the gain and operating voltages are no longer suitable for photon detection.

The preamplifier design employs a self-biasing architecture, leading to a self-stabilized input voltage. The input voltage of the preamplifier is set in the reset phase. During this phase, the reset switch shorts the input to the output and thus regulates the voltage to the point of highest DC gain. After the reset switch opens, the preamplifier is still in a closed loop due to the feedback capacitor, which keeps the input voltage stable, as long as the gain of the preamplifier is high enough. Incoming charges change the input voltage by an amount equal to the output voltage divided by the DC gain. Consequently, for high DC gain values, this change is negligible. Crucially, as long as saturation is avoided, the active feedback loop restricts input voltage variations, keeping the amplifier within its high-gain region irrespective of exact DC gain fluctuations. To strongly reduce the effects of process, temperature, bias, and power supply variations, the system is temperature stabilized, and the raw data undergo several processing steps. The offset (pedestal) is constantly measured and removed from the signal (pedestal tracking), while the gain is made uniform with specific per-strip calibration techniques.


\section{Measurements}

\begin{figure}[htbp]
\centering
(a) \includegraphics[scale=0.11]{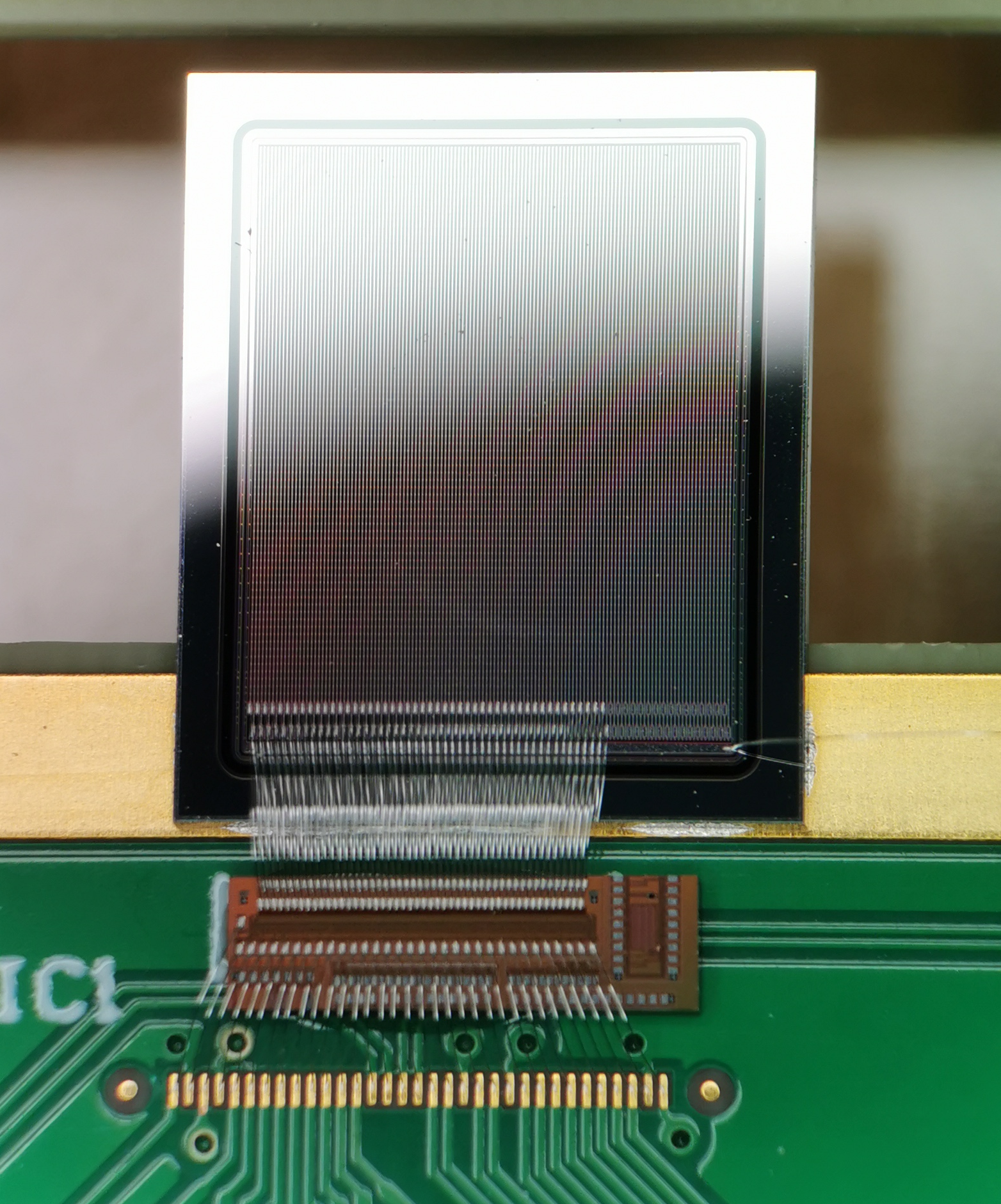}
(b) \includegraphics[scale=0.28]{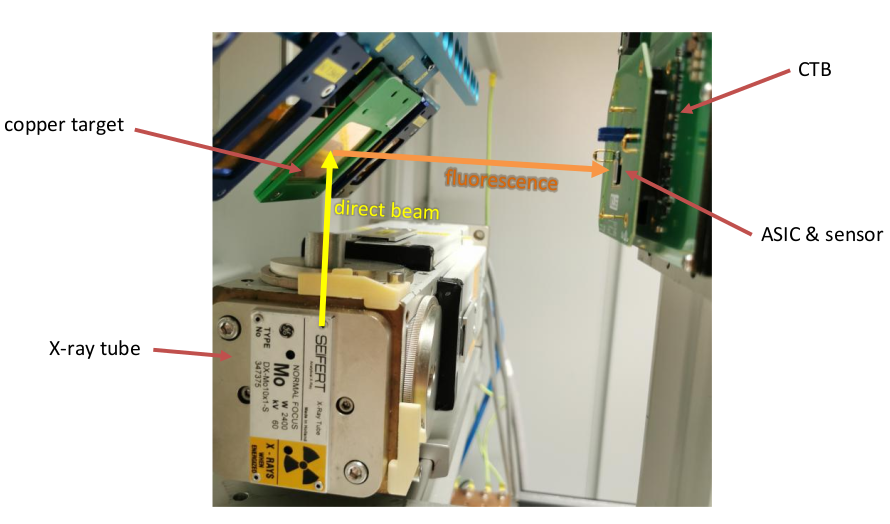}
\caption{(a) Shows the bare Gotthard chip under an optical microscope with wire bonds connected to the adapter board at the bottom and wire bonds connected to a 8 mm long, 50 $\mu$m pitch silicon sensor at the top. (b) Shows the X-ray measurement setup. The X-ray tube generates a direct beam (indicated by the yellow arrow) with a broad spectrum of Bremsstrahlung and characteristic X-rays. This beam is directed at a fluorescence target. The target material then emits specific fluorescence photons (indicated by the orange arrow), which interact with the sensor on the chip test board (CTB).
\label{fig:MeasSetup}}
\end{figure}

 A chip test board (CTB) is used to test and operate the Gotthard prototype ASIC. It provides the flexibility to modify settings, including digital-to-analog converter (DAC) values, control of various on-chip switches, exposure time, and acquisition period, in a rapid manner. Consequently, it is used in all subsequent measurements. The ASIC is glued to an adapter board (Figure~\ref{fig:MeasSetup}(a)) that is connected to the CTB. The CTB provides necessary power supplies to the ASIC, a field-programmable gate array (FPGA), on-board analog-to-digital converter (ADC) for sampling the analog signals from the ASIC, a heat sink with connectors for the chiller, as well as Ethernet and optical fiber connections. The FPGA on the CTB works as a programmable pattern generator which is capable of producing all the control signals required for the ASIC.

In order to evaluate the performance of the new Gotthard prototype in detail, a 450 µm thick silicon microstrip sensor was wire-bonded to the readout ASIC, as shown in Figure~\ref{fig:MeasSetup}(a). This sensor consists of 128 strips, each with a pitch of 50 µm and a length of 8 mm. As shown in Figure~\ref{fig:MeasSetup}(a), only the first 96 of these strips were connected to the ASIC's readout channels, while the remaining 32 strips on the right were left floating. To mitigate the leakage current from the sensor's periphery into the readout strips, the current-collection ring (CCR), namely the innermost ring of the guard-ring structure, is wire-bonded to ground.

This chapter focuses on a complete characterization of conversion gain, equivalent noise charge (ENC), signal-to-noise ratio (SNR), coupling factor, and detector speed to demonstrate the operating capabilities of the chip. 


\FloatBarrier

The measurements were performed using X-ray fluorescence photons and a pulsed picosecond infrared laser. The fluorescence is produced by directing a collimated X-ray beam from the laboratory tube on a elemental target that emits photons with characteristic energies. Tube voltage and current have been set to 40 kV and 40 mA. K-Line fluorescence photons from different X-ray targets (copper, iron, titanium) are used to determine the gain, SNR, ENC, and strip coupling of the detector, as they emit a well-defined energy for each target. The X-ray measurement setup is shown in Figure~\ref{fig:MeasSetup}(b). The infrared laser is used to determine the signal settling time within the readout ASIC, which will be discussed in section~\ref{subsec:settling}.



\subsection{Conversion gain}


The conversion gain is used to convert the digitized output of every channel, expressed in Analog-to-Digital converter units (ADU) to energy (keV). From Friis's formula \cite{Friis}, the noise in the subsequent stages is influenced by the gain of the first amplification stage. Thus, a high preamplifier gain is expected to minimize the noise contribution of the entire ASIC readout chain. Here, the total gain of all gains in the readout chain is measured and expressed in ADU per keV of photon energy (ADU/keV). 

\begin{figure}[!htbp]
\centering
(a) \includegraphics[width=0.45\textwidth]{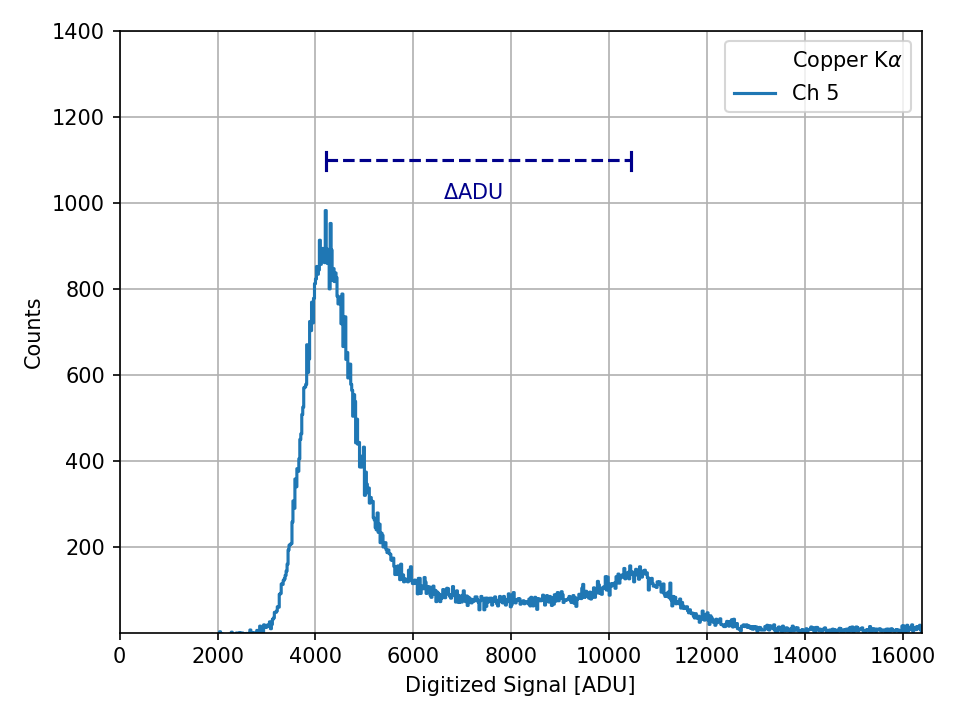}
(b) \includegraphics[width=0.45\textwidth]{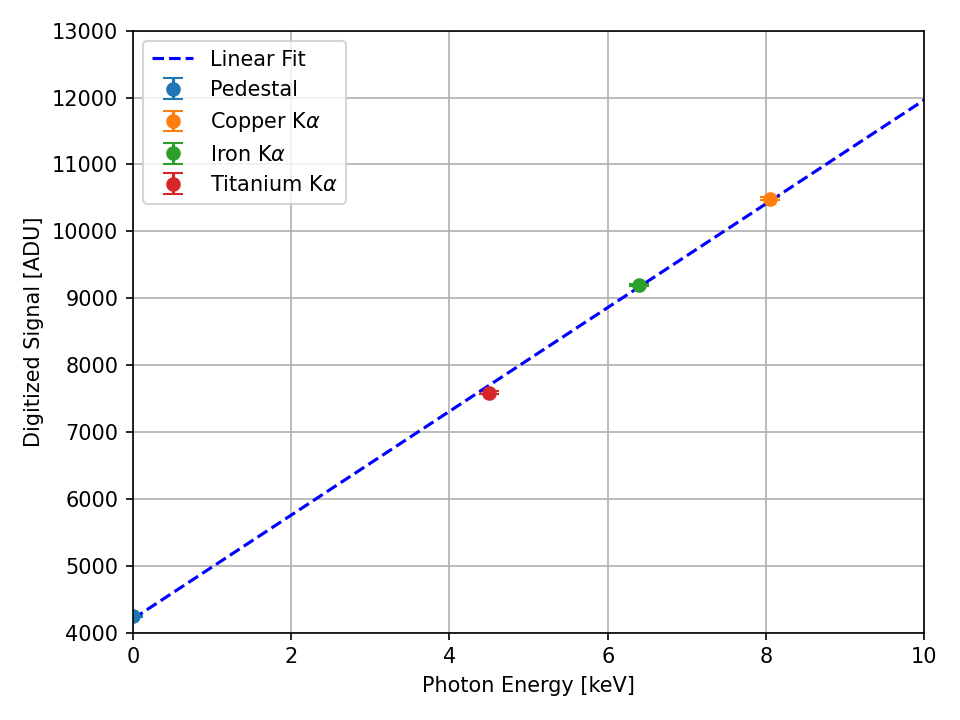}
\caption{(a) Measured spectrum of channel 5 for a copper fluorescence (8.05 keV) measurement of 100k frames. The large peak at the lower ADU value is the noise peak, whose position is also known as the "pedestal". The smaller peak at a higher ADU value corresponds to the single-photon peak. (b) Linear relationship between the signal and the photon energy. Signal response of copper, iron and titanium $K_{\alpha}$ fluorescence are indicated, and show the detectors response for different photon energies. In principle, the slope of the linear fit also corresponds to the gain value, but was not used for the gain extraction in this work.\label{fig:Histogram}}
\end{figure}

In order to measure the conversion gain, the detector was mounted in the X-ray box in a dark environment and cooled to 20 °C. The sensor was biased at 200V (well above the full depletion value of 120 V) and copper fluorescence was used for characterization. The $K_{\alpha}$ emission at 8.05 keV of the copper target is ideal for measuring the gain, as it is high enough to clearly separate the single photon and noise peaks, yet low enough to avoid saturating the detector in all settings. Thus, the detector must operate in the single-photon regime, in which only single isolated photons hit a strip within the exposure time of 2 $\mu$s, and therefore most frames record either no photon or a single photon. Due to the large area of the strips, longer exposure times lead to the measurement of multiple photons, which is not desired for gain determination. Sufficient statistics are obtained for all channels by capturing 100k frames. Plotting the data from an individual strip in a histogram (Figure~\ref{fig:Histogram}(a)) shows a noise and a single photon peak.


\FloatBarrier

Gaussian models are used to fit the two peaks in order to extract information such as the mean and sigma of the noise and of the single-photon peak. The conversion gain G is calculated as follows:

\begin{equation}\label{eq1}
G \left[\frac{\text{ADU}}{\text{keV}}\right] = \frac{\Delta \text{ADU [ADU]}}{\text{$E_{photon}$ [keV]}}
\end{equation}

\noindent where $\Delta \textrm{ADU}$ refers to the distance between the mean values of the noise and the single-photon peak (shown in Figure~\ref{fig:Histogram}(a)) in ADU and $E_{photon}$ refers to the energy of the fluorescence photons. The linear correlation can be seen in Figure~\ref{fig:Histogram}(b), which serves as a basic verification of the results for different photon energies.

\begin{figure}[!htbp]
\centering
(a) \includegraphics[width=0.45\textwidth]{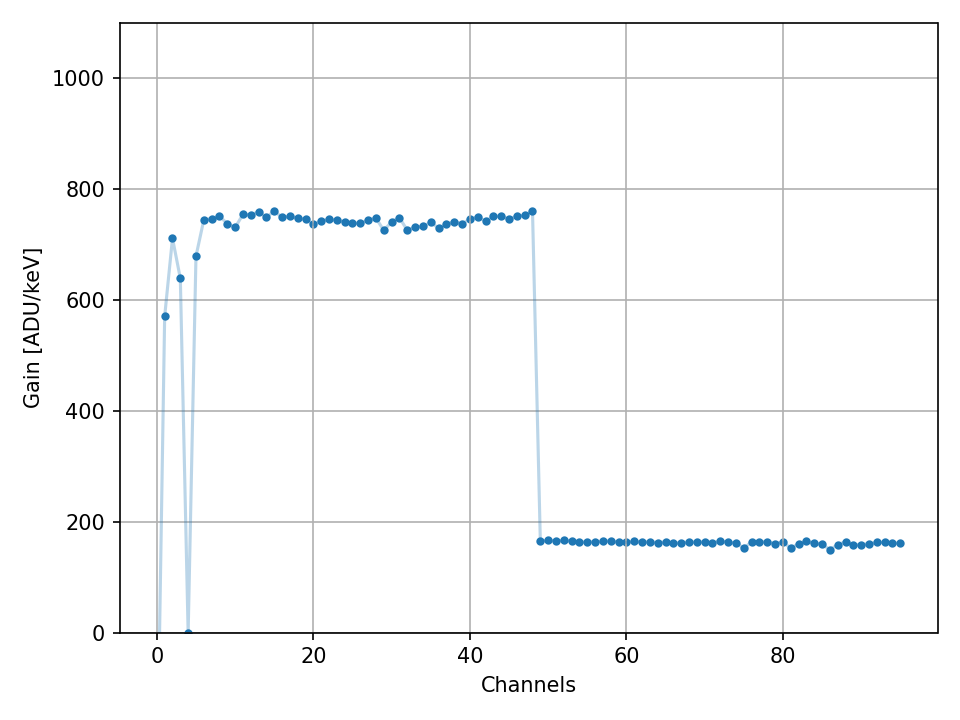}
(b) \includegraphics[width=0.45\textwidth]{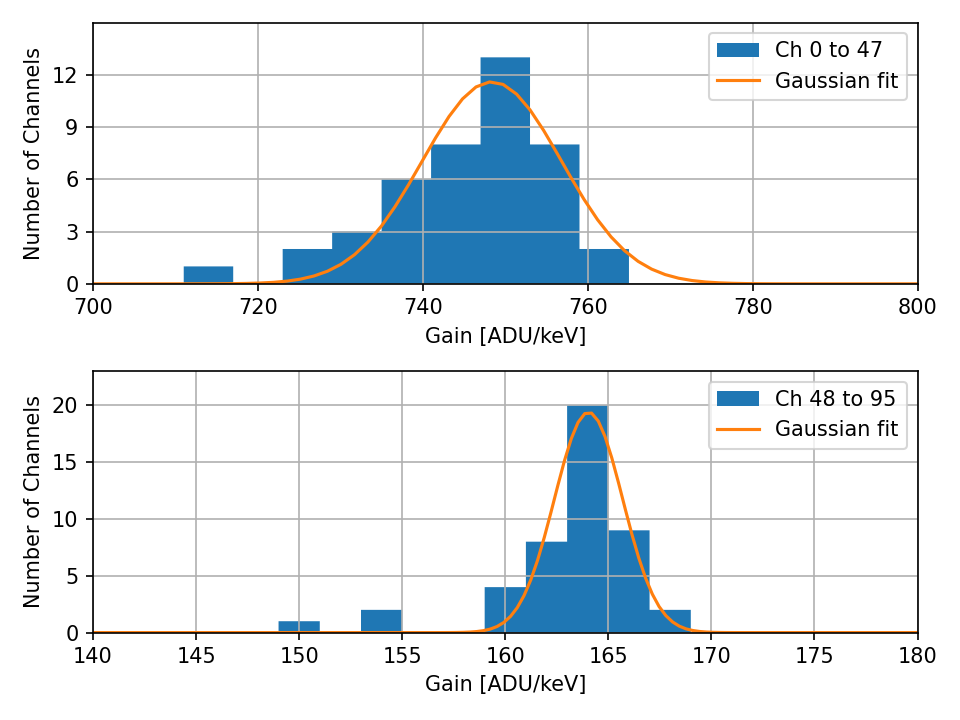}
\caption{(a) The diagram shows the measured gain for each channel at an n-gate voltage of 0.73 V and a p-gate voltage of 0.61 V. The difference in gain between the first and second 48 channels is clearly visible. Channel 4 of this particular ASIC is not functional and is ignored. (b) Histogram of the gain distribution. \label{fig:all_ch_gain}}
\end{figure}
\FloatBarrier

The extracted gain for all channels is shown in figure~\ref{fig:all_ch_gain} (a). In this measurement, the n- and p-gate voltages were set to 0.73 V and 0.61 V, respectively, for the first 48 channels. A flat and uniform gain is observed for almost all channels. Here, the mean gain value of the first 48 channels is 748 ADU/keV and the channel-to-channel variation is about 1.1\%.\footnote{The first few channels show a lower gain which can be explained by their proximity to the grounded guard ring and a narrow guard-ring structure implemented in the sensor. This can result in a greater shared charge between border strips and CCR because of the non-perpendicular electric field distribution in this region. Channel 4 of this particular ASIC is not functional, so its gain is zero.} The second 48 channels show a uniform gain distribution with a mean value of 164 ADU/keV and a channel-to-channel variation of about 1\%.

\begin{figure}[htbp]
\centering
\includegraphics[width=0.7\textwidth]{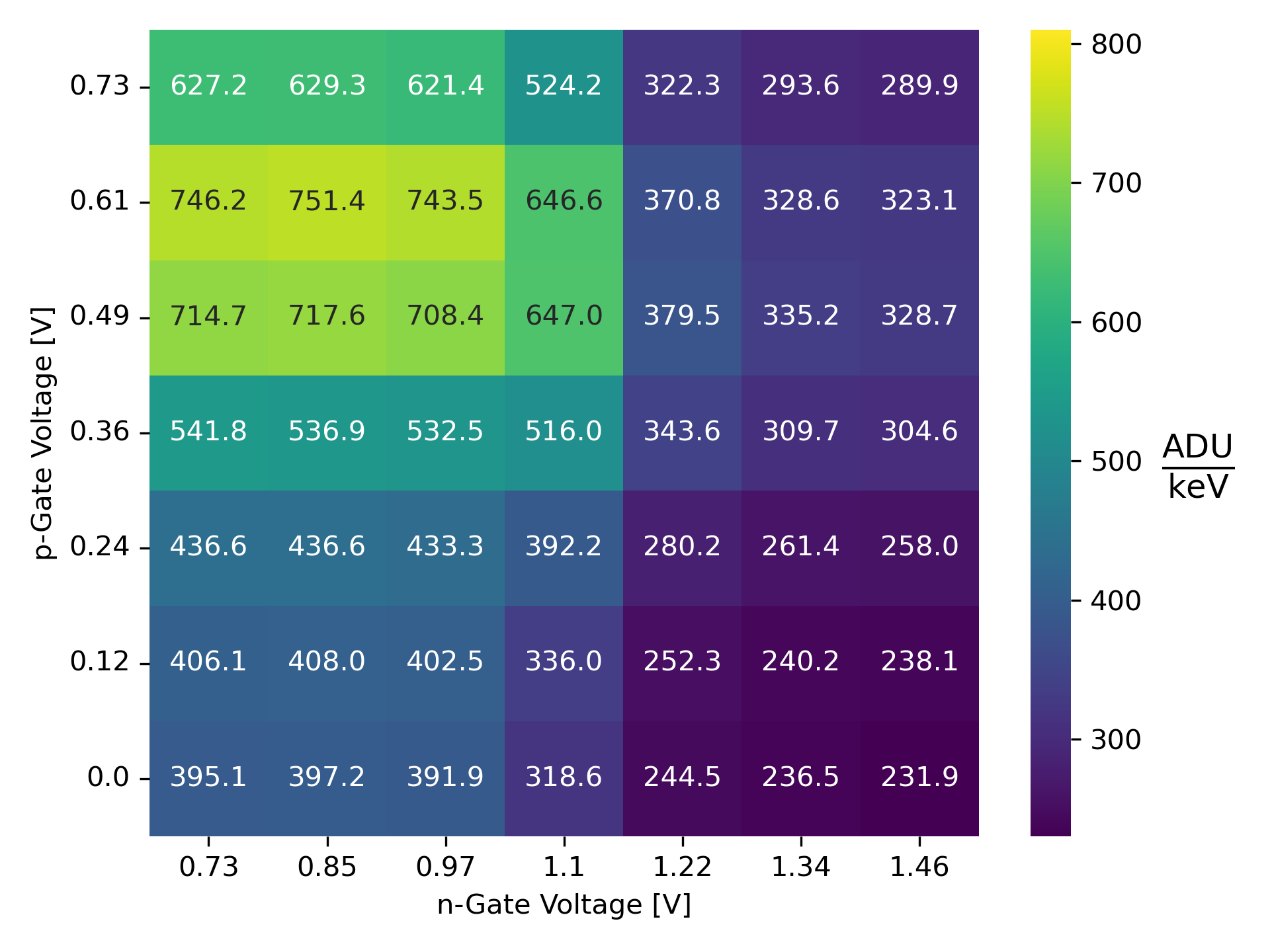}
\caption{2D map of the measured mean conversion gain for various p- and n-gate voltages, representing the entire operationally usable range of the preamplifier. Note that the p- and n-gate voltage range has been adapted in comparison with Figure \ref{fig:DCGain_Map}. \label{fig:2D_gain}}
\end{figure}
\FloatBarrier

Based on the aforementioned method, the conversion gain has been measured and extracted repeatedly at different n- and p-gate voltages. The voltage range was set based on simulated DC gain, working voltage (Figure~\ref{fig:DCGain_Map}), and dark noise measurements. It represents the entire operationally usable range of the preamplifier. The results of the gain measurement are shown in Figure~\ref{fig:2D_gain}. The statistical error is negligible since the maximum error for the 2D map is $\pm$ 7.3 ADU/keV. The highest gain value of 751.4 ADU/keV is found at the coordinate of (0.85 V, 0.61 V). The high-gain region is relatively narrow: within 0.24 V and 0.12 V along the n-gate and p-gate voltage axis, respectively.~\footnote{To give a simplified estimate of the dynamic range, one can approximate the digital range as two-thirds of the $2^{14}$ ADU and divide it by the gain value. This results in an energy range of 14.5 keV at the setting corresponding to the highest gain and 66.4 keV at the lowest gain setting, both of which are acceptable for single-photon detection.}


\subsection{Noise}

The equivalent noise charge (ENC) is a measure of the noise with respect to the input signal in electrons. The noise is influenced by the sensor leakage current, input capacitance, chip bias and the design of readout chain in the ASIC. The ENC can be determined by the following equation:

\begin{equation}
ENC [e^{-}_{rms}] = \frac{\sigma_{dark} [\textrm{ADU}]}{G \left[\frac{\textrm{ADU}}{\textrm{keV}}\right]} \cdot \frac{1000}{3.62 \ [\frac{\textrm{eV}}{\textrm{e-h pair}}]}
\end{equation}

\noindent where $\sigma_{dark}$ corresponds to the output variation of each channel in the dark (pedestal variation), G refers to the measured conversion gain in ADU/keV, 3.62 eV is the average energy required to generate an electron-hole pair in silicon and 1000 is the conversion factor from keV to eV. ENC represents the hypothetical input charge required to produce the same amount of noise at the output, so it is typically specified in $e^{-}_{rms}$. Note that the ENC depends on the integration time and temperature. Here, all values given correspond to an integration time of 2 $\mu$s, 20 °C cooled detector and the larger 256 $k\Omega$ filter resistor. 

\begin{figure}[htbp]
\centering
(a) \includegraphics[width=0.45\textwidth]{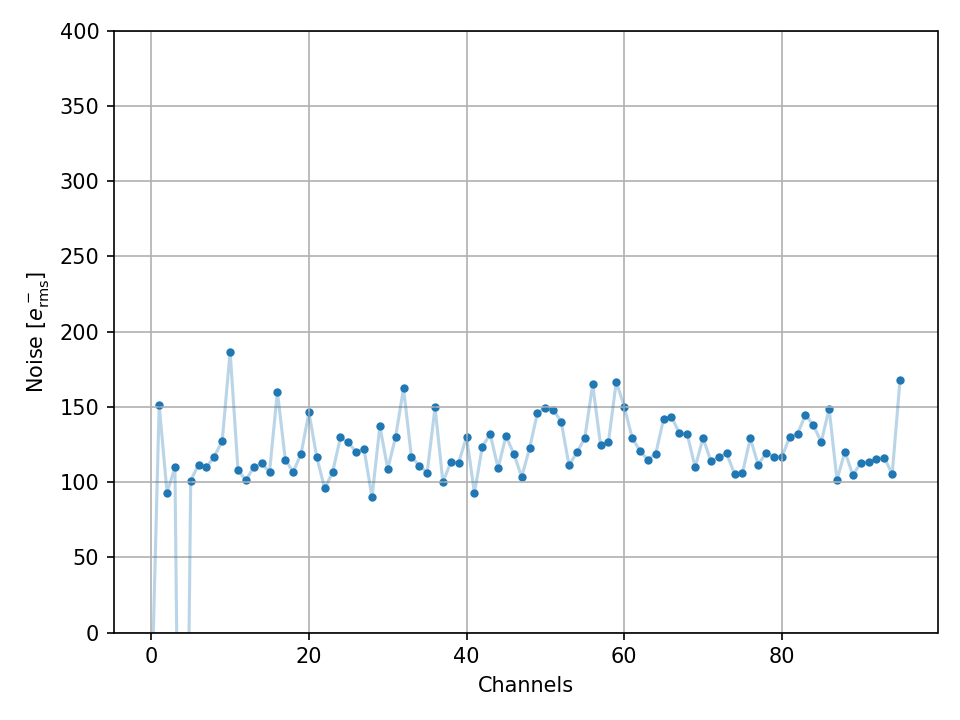}
(b) \includegraphics[width=0.45\textwidth]{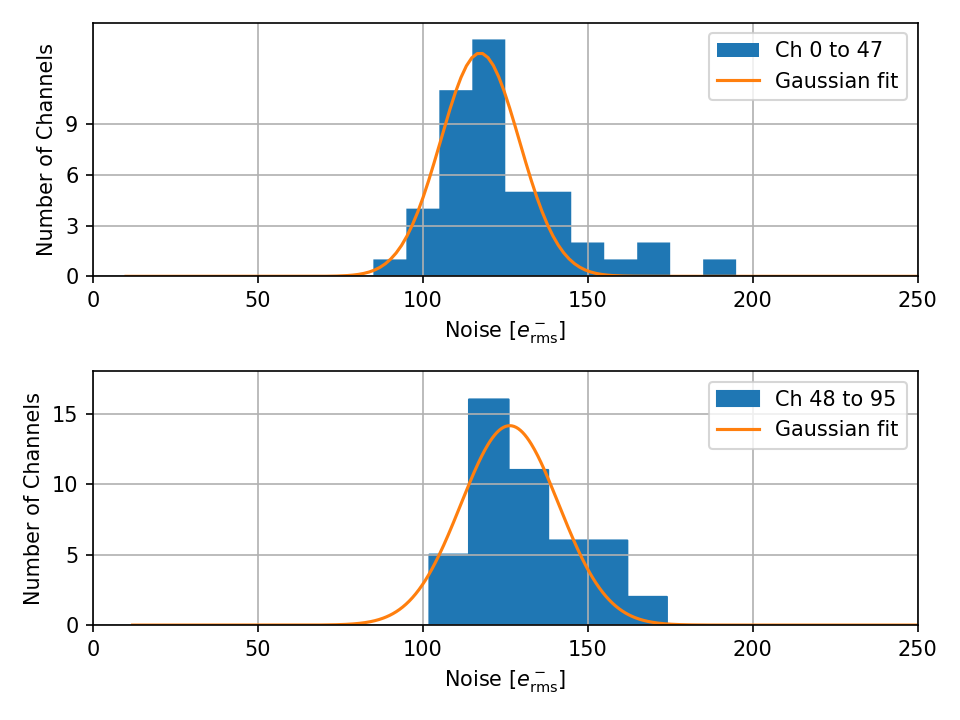}
\caption{(a) The diagram shows the measured ENC values of each channel for an n-gate voltage of 0.97 V and a p-gate voltage of 0.36 V. Channel 4 of this particular ASIC is not functional and can be ignored. (b) Histogram of the noise distribution. \label{fig:all_ch_noise}}
\end{figure}
\FloatBarrier

The result of the large filter resistor and an n-gate voltage of 0.97 V and a p-gate voltage of 0.36 V (Figure~\ref{fig:all_ch_noise}(a)) shows a very low noise behavior, with a mean ENC of 111 $e^{-}_{rms}$. Compared to Gotthard II, with a specification of 270 $e^{-}_{rms}$ \cite{XES1}, the noise in the new prototype ASIC is improved by a factor of 2.4. A relatively large channel-to-channel variation of 10\% between the first 48 channels is observed, while some channels have noise levels higher than 150 $e^{-}_{rms}$ and others reach levels lower than 100 $e^{-}_{rms}$, as shown in Figure~\ref{fig:all_ch_noise}(b). The second 48 channels have slightly higher noise characteristics with a nominal ENC value of 120 $e^{-}_{rms}$ and a channel-to-channel variation of 11\%. These noise levels are primarily attributable to process-induced variations in the strips, residual local fluctuations in the supply voltage, and elevated sensor leakage currents.

\begin{figure}[htbp]
\centering
\includegraphics[width=0.7\textwidth]{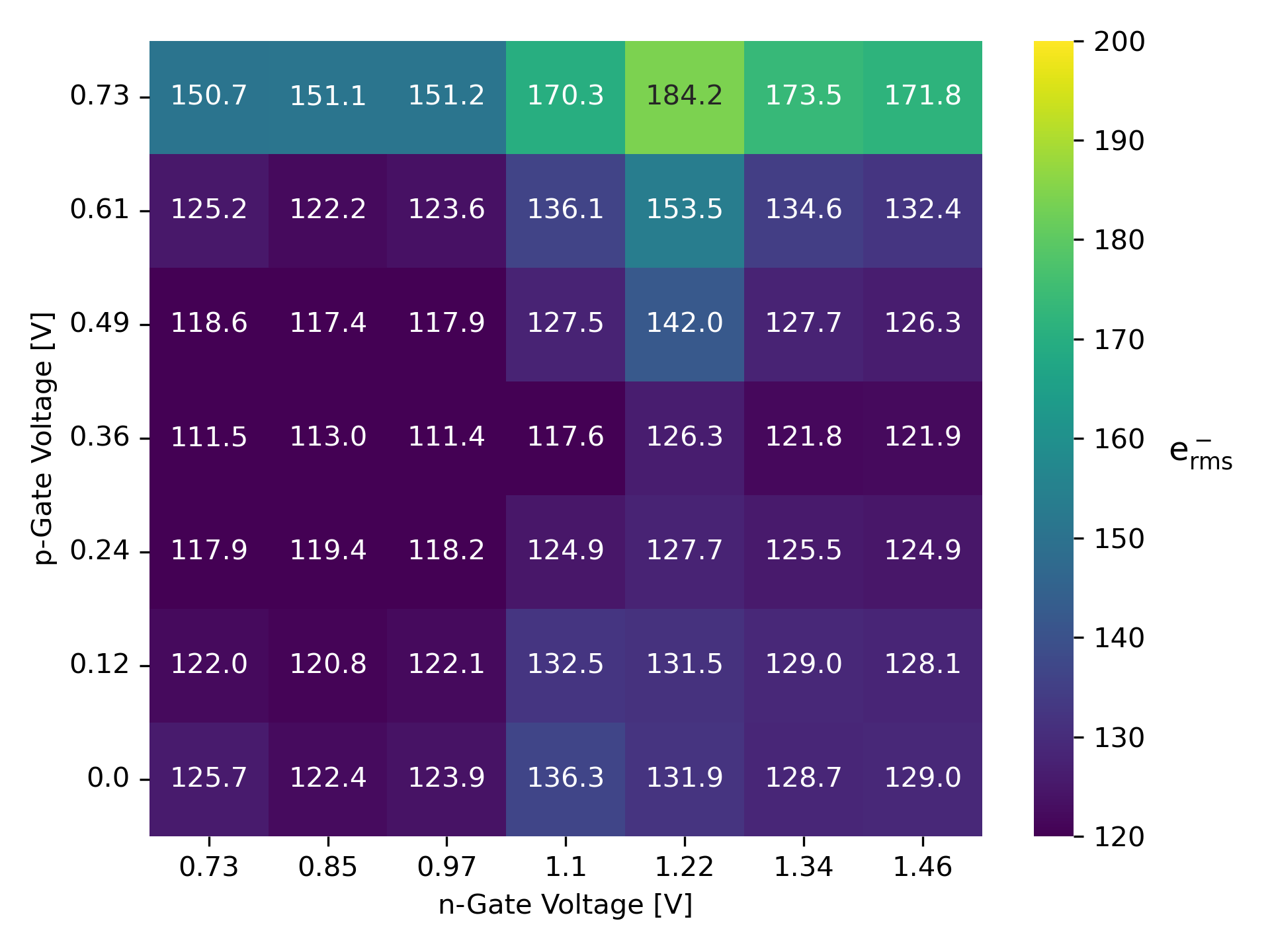}
\caption{2D map of the measured mean ENC for various p- and n-gate voltages. \label{fig:2D_noise}}
\end{figure}
\FloatBarrier

Figure~\ref{fig:2D_noise} shows the noise performance for different n- and p-gate voltages. The statistical error is negligible since the maximum error for the 2D map is ± 1.3 $e^{-}_{rms}$. The minimum mean ENC of 111.4 $e^{-}_{rms}$ is observed at 0.97 V n-gate voltage and 0.36 V p-gate voltage and the channel-to-channel variation is shown in Figure~\ref{fig:all_ch_noise}. The highest noise value of 184.2 $e^{-}_{rms}$ observed in the 2D map is still lower than that of Gotthard-II, which has a much smaller filtering resistance at the output of the preamplifier~\cite{XES1}. Gotthard-II was previously tested with multiple large filter resistors, where the minimum achievable noise is around 200 $e^{-}_{rms}$. All further improvements, from 200 $e^{-}_{rms}$ down to the best observed 111 $e^{-}_{rms}$ in the prototype, are therefore associated with the new preamplifier design, readout speed, the removal of feedback circuitry used for dynamic gain switching and improved CDS gain. Although a higher preamplifier gain improves noise performance in subsequent stages, here the lowest noise level is not achieved at the highest gain setting. Adjusting the p- and n-gate voltages affects the gain and noise behavior of the transistors. Therefore, improving the gain could also result in a stronger increase in noise, and with multiple parameters being changed, identifying the underlying cause is not possible without a more complex investigation.

Noise measurements were performed using large and small filtering resistances in the ASIC. Compared to the results from the high filter resistance discussed above, the smaller filter resistance configuration increases the ENC by 15-20\% but also decreases the time constant of the RC circuit, consequently improving the detector's speed, as discussed in section~\ref{subsec:settling}.

\subsection{Signal-to-Noise Ratio}

The signal-to-noise ratio (SNR) is an important parameter that indicates the quality of the single-photon detection. An SNR of 5 is the absolute minimum required for single photon detection, as otherwise the signal cannot be reliably distinguished from the noise. The following Equation~\ref{eq:snr} is used to calculate the SNR: 

\begin{equation}
\label{eq:snr}
SNR = \frac{\Delta \text{ADU [ADU]}}{\text{$\sigma_{dark}$ [ADU]}}
\end{equation}

\noindent where $\sigma_{dark}$ corresponds to the noise in ADU from the dark measurement and $\Delta \textrm{ADU}$ to the distance between the mean value of the noise peak and single-photon peak. 

\begin{figure}[htbp]
\centering
\includegraphics[width=0.7\textwidth]{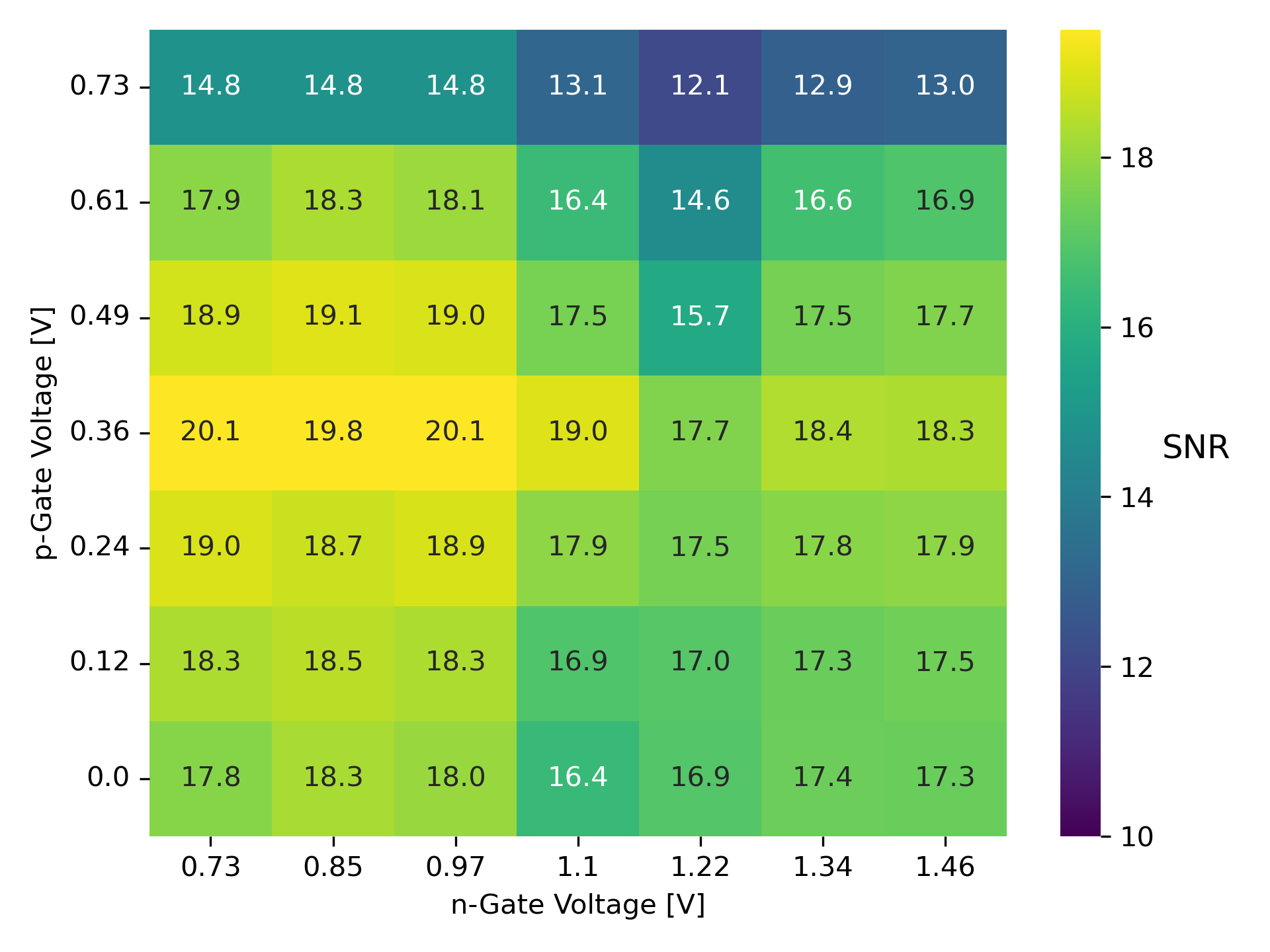}
\caption{2D map of the measured mean SNR for 8.05 keV X-ray fluorescence at various p- and n-gate voltages. \label{fig:2D_SNR}}
\end{figure}
\FloatBarrier

Figure~\ref{fig:2D_SNR} shows the determined SNR for 8.05 keV X-ray fluorescence photons at different n- and p-gate voltages. The statistical error is negligible since the maximum error for the 2D map is ±~0.2. A maximum SNR of 20.1 can be obtained in the minimum noise setting with a p-gate voltage of 0.36 V and an n-gate voltage of 0.97 V. The mean SNR value of the second 48 channels is around 17.5. Compared to the SNR of 7.5 (for copper fluorescence) of Gotthard II, this is a major improvement. These results suggest that an SNR above 5 is expected for photon energies between 2 and 2.5 keV.

\subsection{Coupling factor}



For strip detectors, the elongated strips can cause substantial interstrip capacitance, which can lead to non-negligible cross-talk between adjacent channels. This cross-talk is characterized by a coupling factor $k$, defined as the fractional charge measured by a neighboring channel relative to the charge collected in the primary channel. The coupling factor depends on many factors, such as interstrip capacitance, feeback capacitance, DC gain of the CSA, etc. Further details can be found in \cite{Coupling1,Coupling2,Coupling3}.

\begin{figure}[htbp]
\centering
(a) \includegraphics[width=0.45\textwidth]{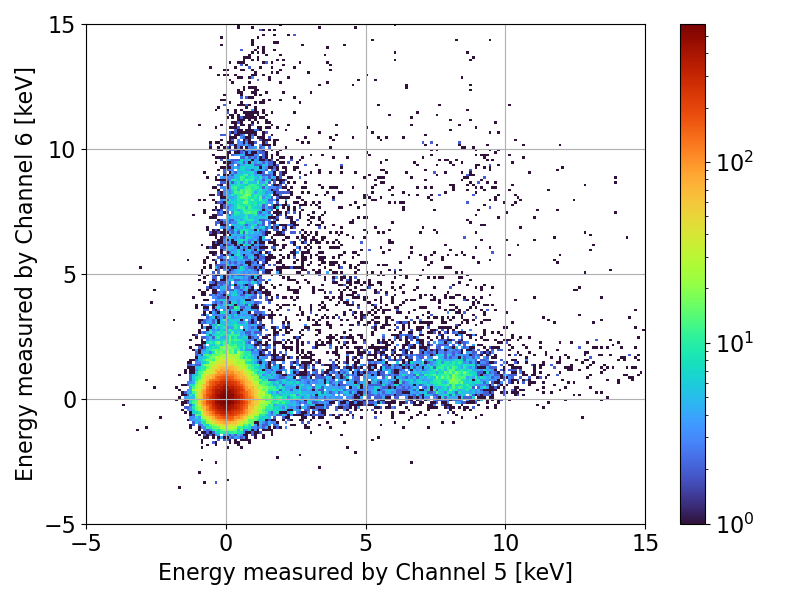}
(b) \includegraphics[width=0.45\textwidth]{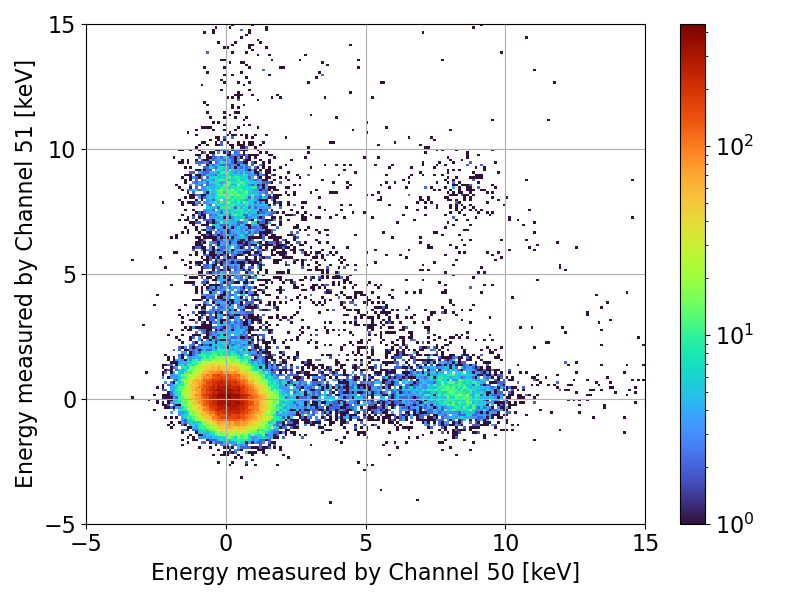}
(c) \includegraphics[width=0.45\textwidth]{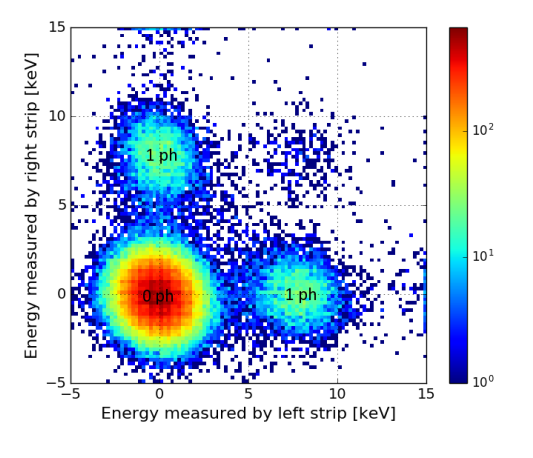}
\caption{The three 2D histograms show the energy correlation maps, with the color scale indicating the number of counts per bin. (a) corresponds to channels 5 and 6, so the first 48-preamplifier design at a p-gate voltage of 0.36 V and a n-gate voltage of 0.97 V. (b) belongs to channels 50 and 51, for which the second 48-preamplifier design applies. (c) relates to the Gotthard 1.7 detector \cite{Coupling1}, which has exceptionally low strip coupling but much higher noise compared to the new front-end prototypes. The improved noise performance is evident from the significantly smaller extent of the peaks in (a) and (b) compared to (c). The coupling performance is discussed in the paragraph below Figure~\ref{fig:2D_coupling}. \label{fig:2D_energy_corr}}
\end{figure}

In order to determine the coupling factor, X-ray measurements were performed using 8.05 keV copper fluorescence hitting the strip side of the sensor. With an attenuation length of ~70 µm \cite{ATTEN}, the photons are absorbed relatively close to the strips within the 450 µm thick sensor, and thus the coupling factor should not be influenced much by the charge sharing effect. From the measurement data, pedestal correction is first applied to every frame of a specific channel, after which the signal is converted to energy using the measured conversion gain. The same process is repeated for its neighboring channel, and a correlation map can be obtained between the two neighboring strip channels on a frame-by-frame basis. The results are plotted on a 2D histogram (Figure~\ref{fig:2D_energy_corr}).\footnote{Negative values for measured energy originate from our baseline calibration and the statistical nature of electronic noise. In our data processing, we define the zero-energy point as the mean of the 0-photon noise peak. Because this electronic baseline noise follows a symmetric Gaussian distribution centered around this mean, roughly half of the noise fluctuations will naturally fall into the negative energy region. Therefore, these values represent normal electronic noise fluctuations rather than physically negative energy events.}


\FloatBarrier

\begin{figure}[htbp]
\centering
(a) \includegraphics[width=0.45\textwidth]{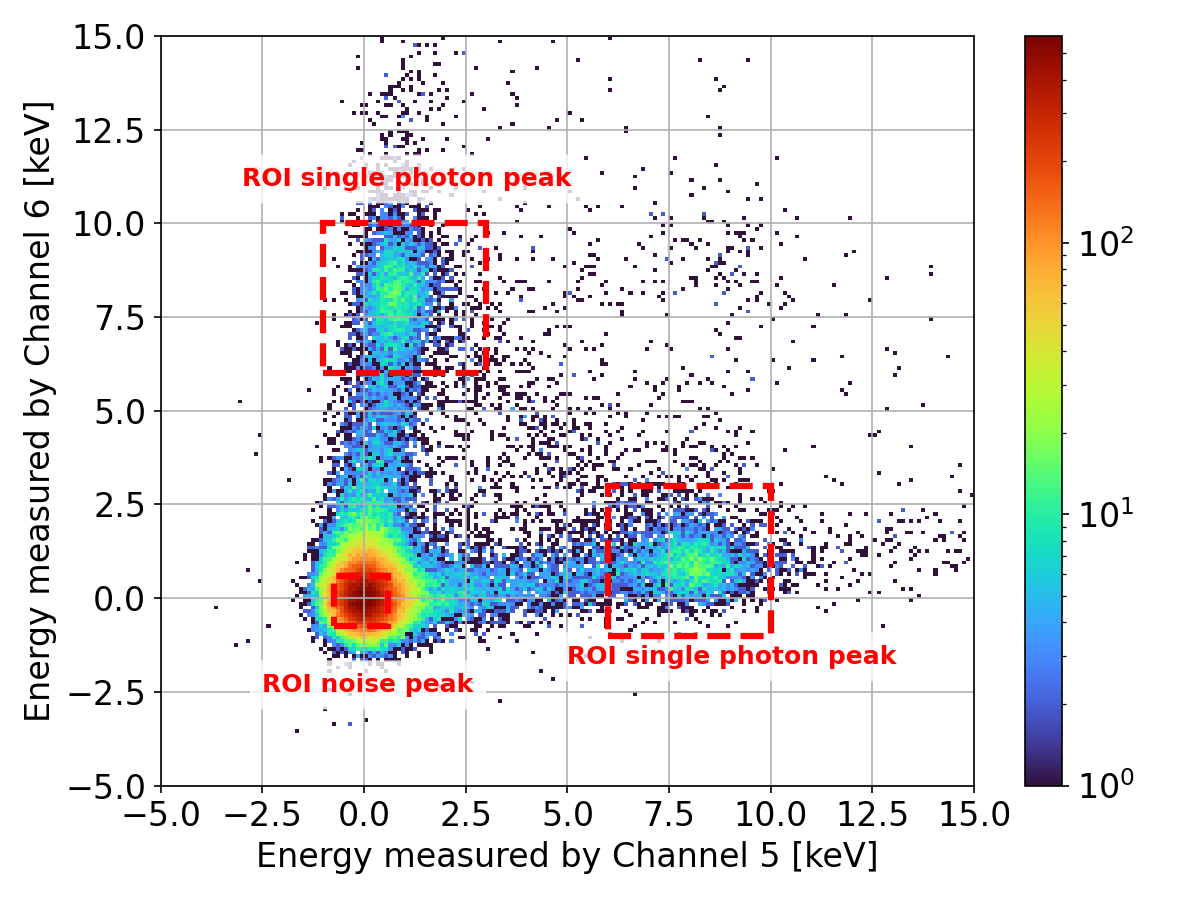}
(b) \includegraphics[width=0.45\textwidth]{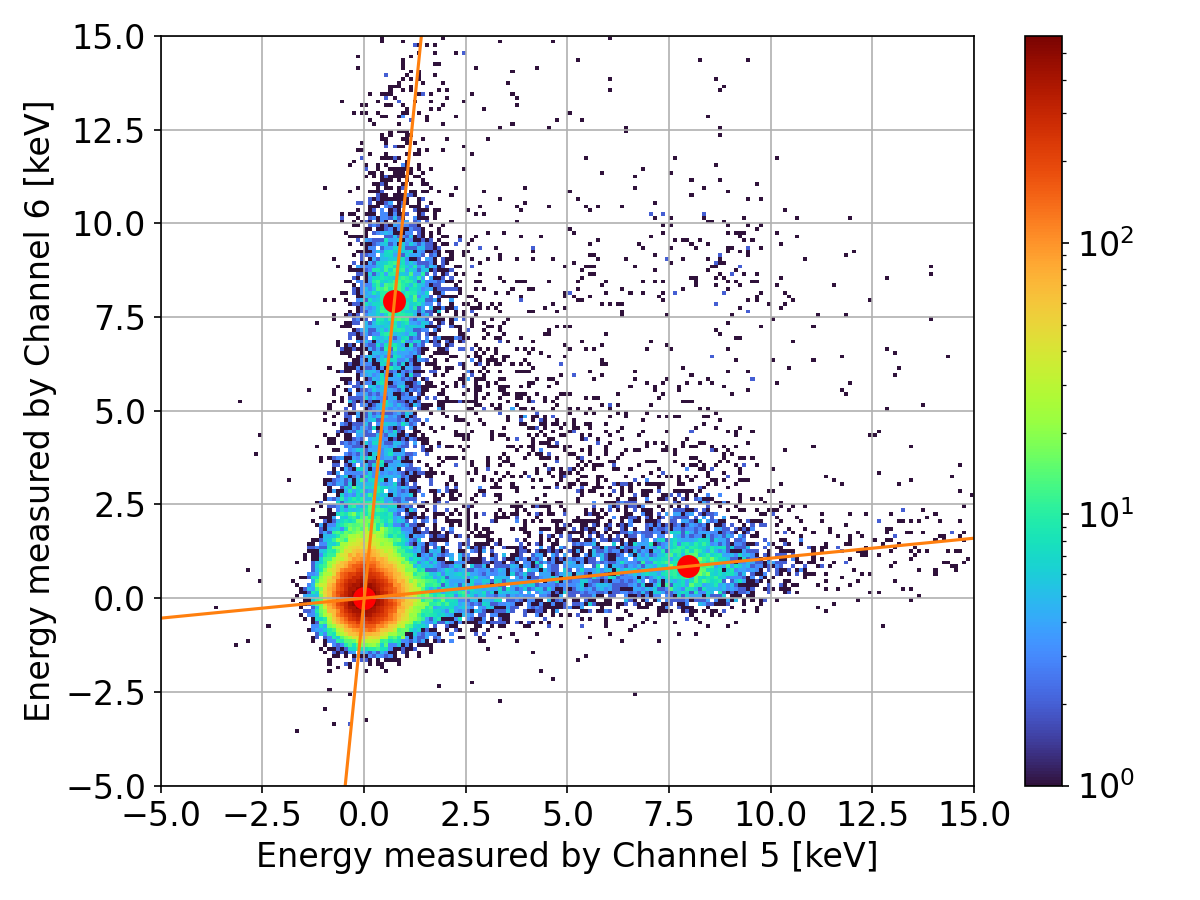}
\caption{The two energy correlation maps show the process of extracting the coupling factor. The color scale indicates the number of counts per bin. (a) corresponds to step 1, where three ROIs are illustrated with red dashed rectangles. (b) refers to step 2, where the red dots mark the centroid points, and the orange linear functions represent the strip coupling. The slope of these functions in percent corresponds to the coupling factor. \label{fig:ECM_ROI}}
\end{figure}

\begin{figure}[htbp]
\centering
\includegraphics[width=0.7\textwidth]{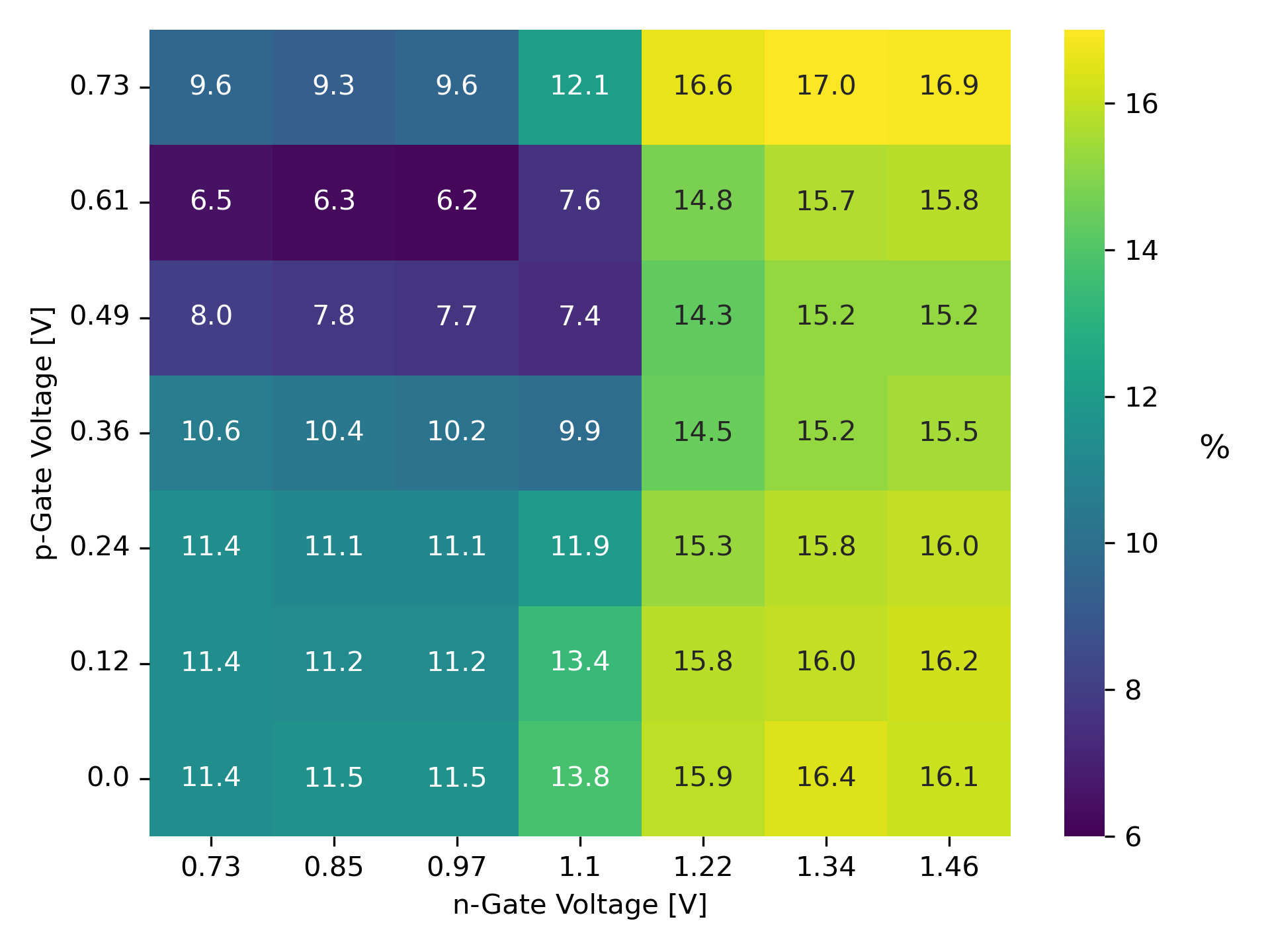}
\caption{2D map of the measured mean coupling factor for various p- and n-gate voltages. \label{fig:2D_coupling}}
\end{figure}

The improved noise performance is clearly observable, as the peaks of the top plots have a significantly smaller diameter than those of the bottom plot of Gotthard 1.7 (a similar design to Gotthard II \cite{signal_settling}). The coupling factor expresses the amount of coupled charge as a percentage and is extracted as follows:

\begin{enumerate}
    \item The centroid of each peak is determined. Three regions of interest (ROIs) are defined around these peaks, as shown in Figure~\ref{fig:ECM_ROI}(a). The data points within these regions are then projected onto the x- and y-axes and fitted with Gaussian curves. The mean of each resulting curve corresponds to one of the peaks' coordinates.
    \item A linear function is used to connect the noise centroid at (0,0) to the coordinates of each single photon peak, as shown in Figure~\ref{fig:ECM_ROI}(b).
    \item The coupling factor is defined as the slope of the linear function in percent.
    \item The mean of the two slopes is used to provide a single number that can be used for comparison and plotted on a 2D map (Figure~\ref{fig:2D_coupling}).
\end{enumerate}

\FloatBarrier

\FloatBarrier

Figure~\ref{fig:2D_coupling} shows the extracted 2D map of the coupling factor for the first 48 channels across various p- and n-gate voltage combinations. The statistical error is negligible since the maximum error is ± $0.3\%$. The distribution of the low-coupling region closely aligns with the simulated 2D DC gain map (shown in Figure~\ref{fig:DCGain_Map}), demonstrating the reliability of the simulation. Nevertheless, for example, at the point of highest signal-to-noise ratio (0.97 V, 0.36 V), the measured coupling factor is $10.2\%$. This result is notably higher than the values reported for the second 48 channels (2\%) and Gotthard 1.7 (0.8\%) \cite{Coupling1}. Given the high simulated DC gain $A_{DC}$ of 730 (at highest SNR) for the first 48 channels (Figure~\ref{fig:DCGain_Map}(a)), a lower coupling factor was initially expected in section~\ref{subsec:simulation}. The discrepancy can be resolved by examining the effective feedback capacitance $C_{eff}$. Charge carriers generated in the sensor are only integrated onto the preamplifier feedback capacitor if $C_{eff}$ is greater than the sensor capacitance, $C_{sensor}$, which is dominated by the interstrip capacitance, $C_{int}$. The parameter $C_{eff}$ is defined as the physical feedback capacitance ($C_{f}$) plus the parasitic feedback capacitance of the preamplifier multiplied by the DC voltage gain ($A_{DC}$). With a previously measured interstrip capacitance of 392.9 fF \cite{Coupling2}, the design values for the feedback capacitor and parasitic capacitance, and the simulated DC gain, the expected coupling factor $k$ can be estimated using the following equation \cite{Coupling2}: 

\begin{equation}
\label{eq:coupling}
k = \frac{Q^{i+1}}{Q^{i}} = \frac{C_{int}}{(A_{DC} + 1) \cdot (C_f + C_{parasitic})}
\end{equation}

\noindent where $Q^{i}$ and $Q^{i+1}$ correspond to the charges collected by the channel of interest and its direct neighbor, respectively.

For the second 48 channels, with $C_{f}$ of 6 fF, parasitic capacitance $\approx$ 40 fF \cite{Coupling2}, and $A_{DC}$ of 400, the estimated coupling factor is 2.1\%, which agrees with the measured 2\%. For Gotthard 1.7, with $C_{f}$ of 13 fF, parasitic capacitance of 40 fF, and $A_{DC}$ of 900  \cite{G17}, the estimated value is 0.8\%, also consistent with the literature \cite{Coupling1}.

For the first 48 channels, the parasitic capacitance in the preamplifier loop is not known. However, within the high-SNR region of the map in Figure~\ref{fig:2D_coupling}, we consider the feedback capacitance to be dominated by its design value, as supported by the following calculation. Using a simulated $A_{DC}$ of 730 (at the highest SNR point), a $C_{f}$ of 6 fF with negligible parasitic capacitance, and $C_{int}$ = 392.9 fF, the predicted coupling factor is 8.9\%. The measured value of ~10\% is close to this prediction. The elevated capacitive coupling in these channels is therefore likely caused by a slightly lower actual DC gain and the low effective capacitance of the preamplifier feedback loop.

The observed differences in parasitic capacitances arise from variations in both the layout and the circuit design of the preamplifiers. At the layout level, the n-voltage metal line of the first 48 channel design is routed between the input and output metal lines and acts as a shield, isolating the parasitic coupling between these two nodes. This metal line is not included in the second 48 channel design. According to post-layout extractions, this shielding results in almost 0 fF parasitic capacitance for the first 48 channels and
approximately 4 fF for the second 48 channels without the shielding. This layout effect explains a lower parasitic capacitance for the first 48 channels; however, it is insufficient to explain the large overall discrepancy of approximately 40 fF for the second 48 channels. The primary cause of the large parasitic in the second 48 channels lies in the circuit topology itself: its two inner MOSFETs introduce an additional parasitic capacitance between their gates and the output node (gate-to-drain). Because this capacitance bridges the input and output, it acts as a Miller capacitance and is therefore multiplied by the amplifier gain. In contrast, the gates of the inner MOSFETs in the first 48 channel design are tied to external p- and n-gate bias voltages rather than the signal path. Consequently, their parasitic capacitance does not bridge the input and output nodes and does not experience the Miller effect. Without this gain multiplication, the effective parasitic capacitance remains significantly smaller than in the second design, which explains the higher overall coupling despite the higher DC gain.


\subsection{Signal settling time}
\label{subsec:settling}

\begin{figure}[htbp]
\centering
\includegraphics[width=0.75\textwidth]{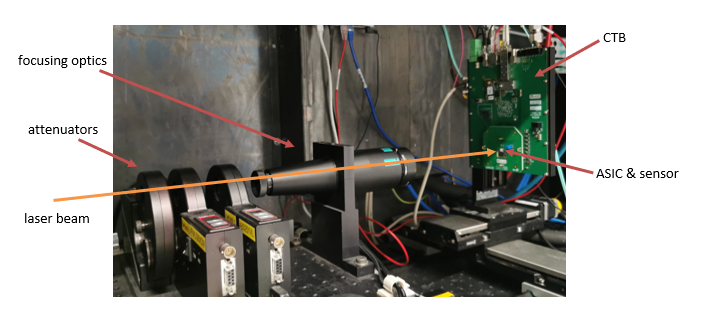}
\caption{The image shows the laser measurement setup. The CTB, which has the ASIC and silicon strip sensor mounted onto it, is positioned on a 3-axis motorised stage on the right-hand side of the picture. Focusing optics are located in the centre of the image, and attenuation filters are to be found on the left. The laser driver and laser diode are mounted below the attenuators, where the laser beam is coupled into an optical fibre to guide it towards the optics and onto the sensor. \label{fig:IR_Setup}}
\end{figure}

The time constant $\tau$ of the RC filter stage is crucial to the imaging speed of the detector as it determines how long it takes for a signal created by incoming photons to settle. In order to determine the signal settling time through the RC filter, a picosecond pulsed infrared laser with a wavelength of 1030 nm and a FWHM of 73 ps is used, similar  to \cite{signal_settling, signal_settling2}.  The experimental setup is shown in Figure~\ref{fig:IR_Setup}. The laser beam is focused on a single strip of the first 48 channels, as well as on one of the second 48 channels. Channels 11 and 73 are arbitrarily selected.

\FloatBarrier

\begin{figure}[htbp]
\centering
\includegraphics[width=0.7\textwidth]{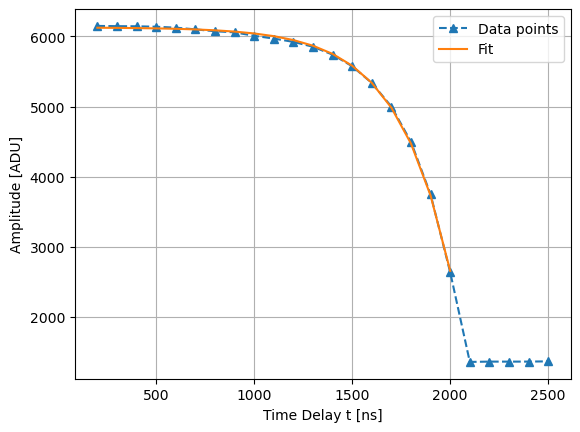}
\caption{The diagram shows the delay scan result of channel 73 with the large filter setting, as an example. Blue markers illustrate the mean amplitude for each measured time delay. The orange curve shows the exponential fit. Note that the first data point outside the acquisition window is not used for fitting to improve accuracy. Here, the extracted $\tau$ is 270 ns. \label{fig:Ch73}}
\end{figure}

To determine the time constant of the filter stage, the delay time of the laser pulse was scanned over the detector's integration window, particularly towards the end of the window, where the non-settled signal could be observed. The voltage across the sampling capacitor $C_{ss}^{E/O}$ depends on the amount of signal collected onto it before it is disconnected from the preamplifier output. As long as the sampling capacitor charge time is long enough, the full signal created by the laser can be measured. As the laser pulse approaches the falling edge of the integration window, not all of the preamplifer response can be stored in $C_{ss}^{E/O}$ in time before it is disconnected from the preamplifier output. This happens because charging $C_{ss}^{E/O}$ requires a certain time, depending on the capacitance value and resistance between the preamplifier and the capacitor, which can result in incomplete voltage storage on the capacitor. If the laser pulse arrives at the moment the switch opens, no more signal is recorded in $C_{ss}^{E/O}$. Each laser delay point is sampled with 10k frames, and the mean signal is extracted. Plotting this as a function of time results in the sampled charging curve of the RC circuit, as shown in Figure~\ref{fig:Ch73}.

\FloatBarrier

An exponential function, given by Equation~\ref{eq:rc_chargeup}, is used to fit the resulting curve:
\begin{equation}
\label{eq:rc_chargeup}
V(t) = V_{\mathrm{dark}} + V_0 \left(1 - e^{\frac{t-t_0}{\tau}}\right)
\end{equation}
where $V_0$ corresponds to the voltage difference between the dark level $V_{\mathrm{dark}}$ and the fully charged voltage, $t$ denotes the delay time, $t_0$ represents the time offset, and $\tau$ is the time constant of the RC circuit. The time constant $\tau$ is extracted from the fit. The resulting values obtained under different filtering conditions are shown below:

\begin{table}[htbp]
\centering
\caption{Time constant $\tau$ for the highest SNR setting.\label{tab:i}}
\smallskip
\begin{tabular}{lr|c}
\hline
\multicolumn{2}{c|}{time constant $\tau$} & \multirow{2}{*}{investigated channel} \\
\cline{1-2}
small filter resistor & large filter resistor & \\
\hline
173 $\pm$ 4.0  ns& 354 $\pm$ 4.5 ns & Ch 11 (1st preamplifier design)\\
90 $\pm$ 0.4 ns & 270 $\pm$ 3.0 ns & Ch 73 (2nd preamplifier design)\\
\hline
\end{tabular}
\end{table}
\FloatBarrier

The minimum exposure time $t_{(exp,min)}$ represents the minimum time required to fully transfer the signal to the sampling capacitor. Thus, it defines the detector’s maximal speed and is calculated using the equation:
\begin{equation}
t_{(exp,min)} = 5 \cdot \tau
\end{equation}
ensuring that more than 99.3\% of the signal can be collected. The following table presents the result for all settings:

\begin{table}[htbp]
\centering
\caption{Minimum exposure time $t_{exp,min}$ for the highest SNR setting.\label{tab:i}}
\smallskip
\begin{tabular}{lr|c}
\hline
\multicolumn{2}{c|}{minimum exposure time $t_{exp,min}$} & \multirow{2}{*}{investigated channel} \\
\cline{1-2}
small filter resistor & large filter resistor & \\
\hline
865 ns & 1770 ns & Ch 11 (1st preamplifier design)\\
450 ns & 1350 ns & Ch 73 (2nd preamplifier design)\\
\hline
\end{tabular}
\end{table}
\FloatBarrier

To achieve the desired detector speed of 1 MHz for Gotthard, the minimum exposure time must be less than 1 µs. Both preamplifiers with the lower filter connected can achieve this. However, for the large filter resistor design, a speed of only 500 kHz is feasible. Thus, it is suggested to use a smaller filter resistance to satisfy the requirements for a frame rate >1 MHz.

\begin{table}[htbp]
\centering
\caption{Maximum offered frame rate for the highest SNR setting.\label{tab:i}}
\smallskip
\begin{tabular}{lr|c}
\hline
\multicolumn{2}{c|}{maximum frame rate} & \multirow{2}{*}{investigated channel} \\
\cline{1-2}
small filter resistor & large filter resistor & \\
\hline
1 MHz & 0.5 MHz & Ch 11 (1st preamplifier design)\\
1.8 MHz & 0.675 MHz & Ch 73 (2nd preamplifier design)\\
\hline
\end{tabular}
\end{table}
\FloatBarrier

\section{Summary and conclusion}

This paper describes the complete characterization of a new generation analog front-end prototype for the Gotthard detector for applications requiring low noise. Simulations of the DC gain and working voltage were used to predict the detector's performance. The results were then compared with the measurements and the differences were explained. The best-performing settings and potential future developments are discussed in the following passages:

\begin{itemize}
    \item The absolute lowest noise setting is with the preamplifier for the first 48 channels at a n-gate voltage of 0.97 V and a p-gate voltage of 0.36 V and the large filter resistor connected: a noise of 111 $e^{-}_{rms}$ has been found with 10\% channel-to-channel variation. With a measured SNR for 8.05 keV copper $K_{\alpha}$ fluorescence of 20, the minimum detectable energy reaches 2 keV; a major improvement compared to the 5.4 keV of Gotthard-II. In this setting, the detector has a capacitive strip coupling of 10\%, which is on the upper limit of the acceptance range. When operating in continuous imaging/readout mode, a maximum frame rate of 500 kHz can be achieved in this low-noise setting. Alternatively, frame rates exceeding 1 MHz can be achieved with an ENC of 127 $e^{-}_{rms}$ using a smaller filter resistance, corresponding to a minimum detectable single-photon energy of 2.3 keV (with a SNR of 5).
    \item The optimum operating point to achieve the smallest strip coupling in the first preamplifier design is a p-gate voltage of 0.61 V and an n-gate voltage of 0.85 V, resulting in a coupling factor of 6.2\%. Here, the ENC for the smaller filter resistor is 141 $e^{-}_{rms}$, with an observed SNR of 16 for 8.05 keV copper $K_{\alpha}$ fluorescence. This enables the detector to achieve the desired 1 MHz frame rate for future FEL operated in continuous wave (CW) and to detect single photons down to ~2.54 keV.
    \item A compromise with respect to speed, gain and ENC would be the smaller filter resistor and the preamplifier design for the second 48 channels. Key advantages would be a faster frame rate >1 MHz using the smaller filter resistor and a coupling factor of only 2\%. The noise levels would be slightly higher at 150 $e^{-}_{rms}$, which corresponds to a minimum detectable energy of 2.7 keV. Compared to Gotthard II, the noise level is reduced by almost a factor of two, and thus this is still a major improvement. In addition, the conversion gain is $\sim$5 times smaller than the design of the first 48 channels, indicating an increased dynamic range by a factor of 5.
\end{itemize}


The newly implemented analog front-end electronics demonstrate a notable overall reduction in noise levels. While the filter stage introduces a constraint on the detector's speed, a frame rate exceeding 1 MHz remains achievable, confirmed by a time-constant measurement using an infrared laser. The noise levels achieved, which fall below 150 $e^{-}_{rms}$, lower the minimum detectable energy for silicon strip sensors to the 2–3 keV range, an improvement of a factor of 2 compared to its predecessor Gotthard-II currently deployed at the EuXFEL.

The following table compares the first 48 channel design (low-noise prototype for Gotthard 3.0) with its direct competitors such as Gotthard 1.0, 1.5, 2.0 (G1.0, G1.5, G2.0) \cite{G10,G15,XES1} and the Karlsruher Institut für Technologie (KIT) KALYPSO detector \cite{KALYPSO, KALYPSO2}:


\begin{table}[htbp]
\centering
\caption{Detector comparison.\label{tab:i}}
\smallskip
\scriptsize
\setlength{\tabcolsep}{3pt}
\renewcommand{\arraystretch}{1.4}
\begin{tabular}{c|cccccc}
\hline
Detectors & \begin{tabular}[c]{@{}c@{}}G1.0\\(detector system)\end{tabular} & \begin{tabular}[c]{@{}c@{}}G1.5\\(prototype)\end{tabular} & \begin{tabular}[c]{@{}c@{}}G2.0\\(detector system)\end{tabular} & \begin{tabular}[c]{@{}c@{}}KALYPSO\\(detector system)\end{tabular} & \begin{tabular}[c]{@{}c@{}}low-noise prototype\\(highest SNR setting)\end{tabular} & \begin{tabular}[c]{@{}c@{}}low-noise prototype\\(lowest coupling setting)\\\end{tabular}\\
\hline
Fabrication & UBM-130 & UMC-110 & UMC-110 & UMC-110 & UMC-110 & UMC-110 \\
Pitch & 50 $\mu m$ & 50 $\mu m$ & 25 $\mu m$ / 50 $\mu m$ & 50 $\mu m$ & 50 $\mu m$ & 50 $\mu m$\\
Channels & 1280 & 128 & 1280 / 2560 & 1024 & 48 & 48\\
Noise (ENC) & $<$300\,e$^-$ & $<$158\,e$^-$ & $<$300\,e$^-$ & 217\,e$^-$  & 111\,e$^-$ & 141\,e$^-$\\
Coupling Factor & 6\% & 6.2\% & 0.8\% & N/A & 10\% & 6.2\%\\
Frame Rate & \begin{tabular}[c]{@{}c@{}}1 MHz (burst)\\40 kHz (cont.)\end{tabular} & \begin{tabular}[c]{@{}c@{}}40 kHz\\(continuous)\end{tabular} & \begin{tabular}[c]{@{}c@{}}4.5 MHz (burst)\\400 kHz (cont.)\end{tabular} & \begin{tabular}[c]{@{}c@{}}2.7 MHz\\(up to 12 MHz)\end{tabular} & \begin{tabular}[c]{@{}c@{}}0.5 MHz\\(continuous)\end{tabular} & \begin{tabular}[c]{@{}c@{}}1 MHz\\(continuous)\end{tabular}\\
\hline
\end{tabular}
\end{table}
\FloatBarrier

Note that KALYPSO is a Gotthard-based detector for high speed applications. A continuous frame rate of 1 MHz from the low-noise prototype can be achieved by combining an on-chip ADCs, similar to the one employed in Gotthard-II, with a >3 Gbps high speed serializer to stream data out of the readout ASIC.

\end{document}